\documentclass[letterpaper,twocolumn,10pt]{article}
\usepackage{usenix-2020-09}
\usepackage{amsmath}
\usepackage{amssymb}
\usepackage{array}
\usepackage{booktabs}
\usepackage{graphicx}
\usepackage{subcaption}
\usepackage{enumitem}
\setlist{nosep,leftmargin=*}
\usepackage{needspace}
\usepackage{placeins}
\usepackage{xurl}
\usepackage{tikz}
\usepackage{float}
\usepackage{algpseudocode}
\floatstyle{ruled}
\newfloat{algorithm}{t}{loa}
\floatname{algorithm}{Algorithm}
\usetikzlibrary{arrows.meta,patterns,positioning,shapes.geometric,decorations.pathreplacing}
\definecolor{CacheKV}{HTML}{407AA3}
\definecolor{CacheState}{HTML}{BC6B2F}
\definecolor{CacheTransfer}{HTML}{1E7A72}
\definecolor{CacheCollective}{HTML}{78648E}
\definecolor{CacheReplay}{HTML}{A65353}
\tikzset{
  kv history/.style={draw=CacheKV!80!black,fill=CacheKV!12,line width=0.6pt},
  recurrent state/.style={draw=CacheState!75!black,fill=CacheState!18,
                          line width=0.6pt},
  recompute interval/.style={draw=CacheReplay!80!black,fill=CacheReplay!7,
                             pattern=north east lines,
                             pattern color=CacheReplay!75!black,
                             line width=0.55pt}
}
\definecolor{CacheIndex}{HTML}{8A7A2E}
\tikzset{
  ex text/.style={font=\sffamily\fontsize{7}{8}\selectfont,inner sep=1pt},
  ex lab/.style={ex text,fill=white,inner sep=1.5pt},
  ex head/.style={font=\sffamily\fontsize{7.5}{8.5}\selectfont\bfseries,
                  inner sep=1pt},
  tok/.style={draw=black!45,fill=white,line width=0.45pt,
              minimum width=0.46cm,minimum height=0.40cm,inner sep=0pt,
              font=\sffamily\fontsize{7}{8}\selectfont},
  tok kv/.style={tok,draw=CacheKV!80!black,fill=CacheKV!15},
  tok got/.style={tok,draw=CacheTransfer,fill=CacheTransfer!14,
                  line width=0.8pt},
  tok live/.style={tok,draw=black!80,fill=white,line width=1.0pt},
  tok absent/.style={tok,draw=black!30,densely dashed,text=black!40},
  tok query/.style={tok,draw=black,fill=black!78,text=white},
  tok idx/.style={tok,draw=CacheIndex!85!black,fill=CacheIndex!20},
  kv range/.style={kv history,minimum height=0.42cm,inner sep=1pt,
                   font=\sffamily\fontsize{7}{8}\selectfont},
  kv gone/.style={kv range,draw=black!30,fill=white,densely dashed,
                  text=black!40},
  ckpt/.style={circle,draw=CacheState!75!black,fill=CacheState!22,
               line width=0.6pt,minimum size=0.62cm,inner sep=0pt,
               font=\sffamily\fontsize{6.5}{7.5}\selectfont},
  ckpt gone/.style={ckpt,draw=black!30,fill=white,densely dashed,
                    text=black!40},
  ckpt live/.style={ckpt,draw=black!80,fill=white,line width=1.0pt},
  summary/.style={tok,draw=CacheIndex!85!black,fill=CacheIndex!20,
                  minimum width=0.62cm},
  record/.style={draw=black!55,densely dashed,fill=black!4,align=left,
                 line width=0.5pt,inner sep=2.5pt,
                 font=\ttfamily\fontsize{6.3}{7.4}\selectfont},
  replica box/.style={draw=black!50,fill=black!2,line width=0.6pt,
                      rounded corners=2pt},
  reads/.style={-{Stealth[length=2.6pt,width=2.4pt]},draw=black!60,
                line width=0.45pt},
  meta msg/.style={-{Stealth[length=3.2pt,width=2.8pt]},draw=black!80,
                   dashed,line width=0.7pt},
  data xfer/.style={-{Stealth[length=4.6pt,width=4.2pt]},
                    draw=CacheTransfer,line width=1.9pt},
  tl lane/.style={draw=black!30,line width=0.5pt},
  tl event/.style={draw=black!60,fill=white,line width=0.5pt,
                   rounded corners=1pt,align=center,inner sep=1.6pt,
                   minimum height=0.44cm,
                   font=\sffamily\fontsize{6.6}{7.4}\selectfont},
  tl compute/.style={tl event,fill=black!10},
  tl wait/.style={draw=black!55,line width=0.45pt,
                  pattern=north east lines,pattern color=black!45},
  tl free/.style={regular polygon,regular polygon sides=3,
                  shape border rotate=180,draw=CacheReplay!80!black,
                  fill=CacheReplay!25,inner sep=0pt,minimum size=0.26cm},
  strike/.style={draw=CacheReplay!85!black,line width=0.9pt}
}

\newcommand{\sys}{\mbox{\textsc{StarInfer}}}

\newcommand{\secref}[1]{\S\ref{#1}}
\newcommand{\figref}[1]{Figure~\ref{#1}}

\definecolor{archbadge}{HTML}{32817A}
\newcommand{\archstep}[1]{\tikz[baseline=(b.base)]\node[circle,fill=archbadge,text=white,inner sep=0.5pt,minimum size=1.15em,font=\sffamily\bfseries\scriptsize] (b) {#1};}

\hypersetup{
  pdftitle={StarInfer: Pooling Memory at Rack Scale for Inference in Large Scale-Up Domains},
  pdfauthor={Ziming Mao, Zhongjie Chen, Jiaxiang Yu, William X. Zheng, Yifan Qiao, Yang Zhou, Scott Shenker, Ion Stoica},
  citecolor=black,
  urlcolor=black
}
\date{}
\title{\Large\bf \sys{}: Pooling Memory at Rack Scale for Inference in Large Scale-Up Domains}
\author{
{\rm Ziming Mao$^{\dagger}$~~~Zhongjie Chen$^{\S}$~~~Jiaxiang Yu$^{\dagger}$~~~William X.\ Zheng$^{\dagger}$} \\
\vspace{0.05in}
{\rm Yifan Qiao$^{\dagger}$~~~Yang Zhou$^{\ddagger}$~~~Scott Shenker$^{\dagger\diamond}$~~~Ion Stoica$^{\dagger}$} \\
$^\dagger$UC Berkeley~~~$^\ddagger$UC Davis~~~$^\S$Microsoft Research~~~$^\diamond$ICSI\\
}
\makeatletter
\def\@maketitle{\newpage
  \vspace*{1.5em}%
  \begin{center}%
    {\Large\bf \@title \par}%
    \vskip 1.5em
    {\large\lineskip .75em
     \begin{tabular}[t]{c}\@author\end{tabular}\par}%
  \end{center}%
  \vskip 1.5em}
\makeatother

\begin{document}
\raggedbottom
\maketitle
\suppressfloats[t]
\begin{abstract}

Large scale-up domains (e.g. NVIDIA's NVL72, AMD's
Helios) are increasingly deployed for inference workloads%
, typically hosting multiple model replicas.
Unfortunately, existing inference engines
are designed so that each replica independently handles requests with no awareness of other replicas, storing duplicated model weights and KV cache%
. They also lack
communication management in the scale-up domain, such as ensuring traffic priority or eliminating head-of-line blocking. We argue that, given the bandwidth between GPUs has significantly outpaced the memory capacity, inference engines should actively pool and deduplicate
memory at rack scale by leveraging scale-up domain bandwidth between model replicas; and to do so \textit{efficiently}, we need software-based management for concurrent communication. We present \sys{}, with three designs.
First, \sys{} enables cross-replica cache fetching and accounts for
prefix reuse whose required state remains available across replicas and their host memory.
Second, we propose deadline-aware chunking to interleave concurrent transfers and minimize interference based on traffic readiness and deadlines. Third, the prefill replicas retain a different subset of model weights and rely on fetching missing layers from other replicas.
We evaluate across a GB200 NVL16 rack
and a GB300 NVL72 rack
serving multiple replicas of DeepSeek-V3.2,
GLM-5.3, Kimi K3 and Qwen3.8; \sys{}
\looseness=-1 reaches up to $6.5\times$ the peak throughput of the best host-memory baseline on long-document question answering and up to $3.5\times$ on agentic coding traces.%

\end{abstract}

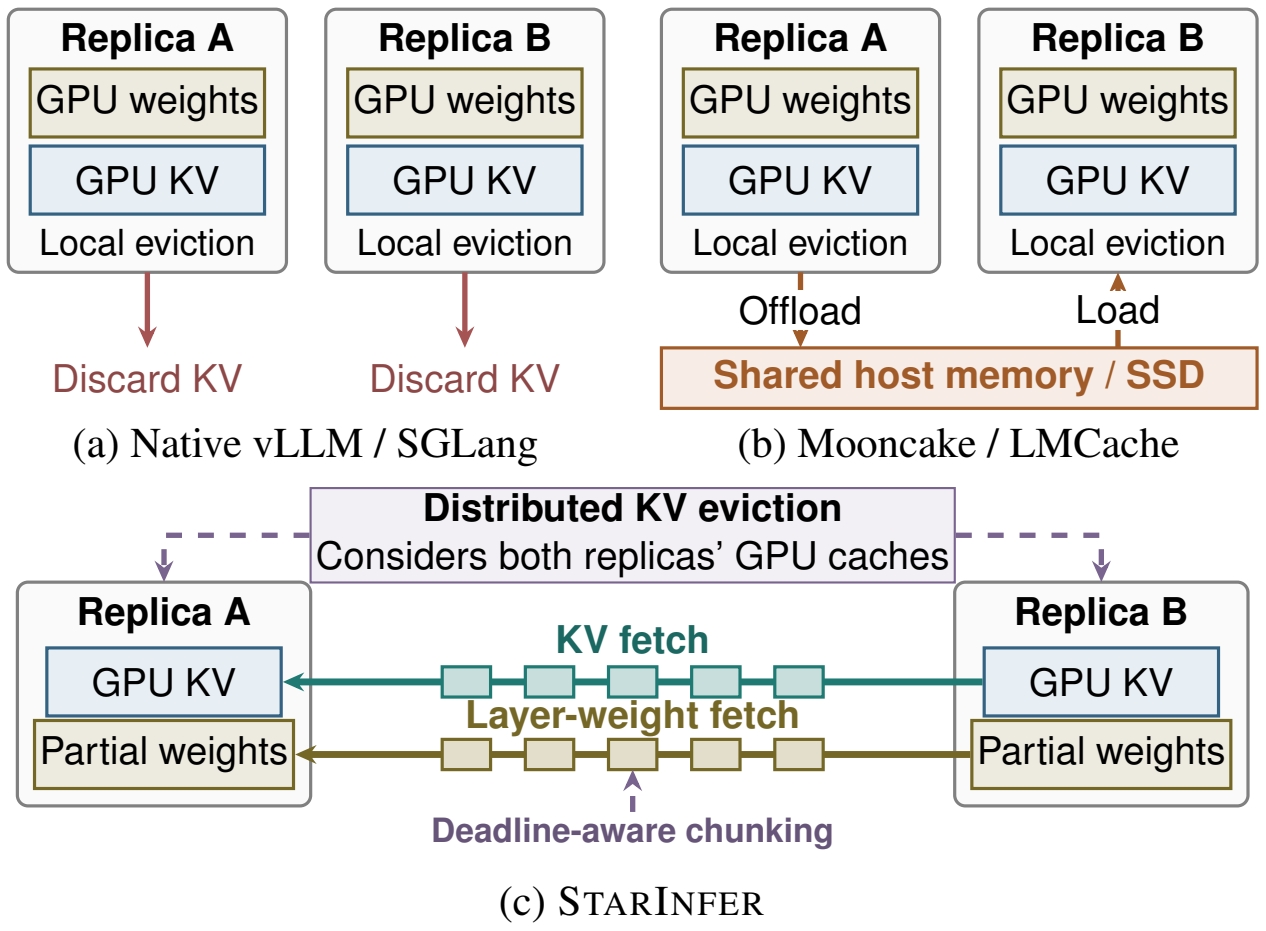
\begin{figure}[t]
  \centering
  \tikzset{
    intro text/.style={font=\sffamily\fontsize{8}{9}\selectfont,
                       inner sep=1pt,align=center},
    intro head/.style={intro text,font=\sffamily\fontsize{8}{9}\selectfont\bfseries},
    intro cache/.style={intro text,kv history,minimum width=1.55cm,
                        minimum height=0.45cm},
    intro weights/.style={intro text,draw=CacheIndex!85!black,
                          fill=CacheIndex!15,line width=0.6pt,
                          minimum width=1.55cm,minimum height=0.45cm},
    intro local/.style={intro text,font=\sffamily\fontsize{7.5}{8.5}\selectfont},
    intro arrow/.style={-{Stealth[length=4pt,width=3.5pt]},line width=1pt},
    intro control/.style={intro arrow,dashed,draw=CacheCollective},
    intro data/.style={intro arrow,draw=CacheTransfer,line width=1.3pt},
    intro weight data/.style={intro arrow,draw=CacheIndex!85!black,
                             line width=1.3pt}
  }
  \begin{subfigure}[t]{0.49\linewidth}
    \centering
    \begin{tikzpicture}[x=1cm,y=1cm]
      \path[use as bounding box] (0,0) rectangle (4.1,2.68);
      \draw[replica box] (0.08,0.92) rectangle (1.92,2.66);
      \draw[replica box] (2.18,0.92) rectangle (4.02,2.66);
      \node[intro head] at (1,2.45) {Replica A};
      \node[intro head] at (3.1,2.45) {Replica B};
      \node[intro weights] at (1,2.04) {GPU weights};
      \node[intro weights] at (3.1,2.04) {GPU weights};
      \node[intro cache] at (1,1.53) {GPU KV};
      \node[intro cache] at (3.1,1.53) {GPU KV};
      \node[intro local] at (1,1.12) {Local eviction};
      \node[intro local] at (3.1,1.12) {Local eviction};
      \draw[intro arrow,draw=CacheReplay] (1,0.92) -- (1,0.42);
      \draw[intro arrow,draw=CacheReplay] (3.1,0.92) -- (3.1,0.42);
      \node[intro text,text=CacheReplay!85!black] at (1,0.22) {Discard KV};
      \node[intro text,text=CacheReplay!85!black] at (3.1,0.22) {Discard KV};
    \end{tikzpicture}
    \caption{Native vLLM / SGLang}
    \label{fig:intro-local-cache}
  \end{subfigure}\hfill
  \begin{subfigure}[t]{0.49\linewidth}
    \centering
    \begin{tikzpicture}[x=1cm,y=1cm]
      \path[use as bounding box] (0,0) rectangle (4.1,2.68);
      \draw[replica box] (0.08,0.92) rectangle (1.92,2.66);
      \draw[replica box] (2.18,0.92) rectangle (4.02,2.66);
      \node[intro head] at (1,2.45) {Replica A};
      \node[intro head] at (3.1,2.45) {Replica B};
      \node[intro weights] at (1,2.04) {GPU weights};
      \node[intro weights] at (3.1,2.04) {GPU weights};
      \node[intro cache] at (1,1.53) {GPU KV};
      \node[intro cache] at (3.1,1.53) {GPU KV};
      \node[intro local] at (1,1.12) {Local eviction};
      \node[intro local] at (3.1,1.12) {Local eviction};
      \draw[draw=CacheState!85!black,fill=CacheState!12,line width=0.6pt]
        (0.08,0.02) rectangle (4.02,0.42);
      \node[intro text] at (2.05,0.22) {\textcolor{CacheState!85!black}{\textbf{Shared host memory / SSD}}};
      \draw[intro arrow,draw=CacheState!85!black] (1,0.92) -- (1,0.42);
      \draw[intro arrow,draw=CacheState!85!black] (3.1,0.42) -- (3.1,0.92);
      \node[intro text,fill=white] at (1,0.67) {Offload};
      \node[intro text,fill=white] at (3.1,0.67) {Load};
    \end{tikzpicture}
    \caption{Mooncake / LMCache}
    \label{fig:intro-offload-cache}
  \end{subfigure}

  \par\vspace{2pt}
  \begin{subfigure}[t]{\linewidth}
    \centering
    \begin{tikzpicture}[x=1cm,y=1cm]
      \path[use as bounding box] (0,0) rectangle (8.3,2.52);
      \draw[replica box] (0.08,0.42) rectangle (2.02,1.9);
      \draw[replica box] (6.28,0.42) rectangle (8.22,1.9);
      \node[intro head] at (1.05,1.68) {Replica A};
      \node[intro head] at (7.25,1.68) {Replica B};
      \node[intro cache] (receiver) at (1.05,1.24) {GPU KV};
      \node[intro cache] (source) at (7.25,1.24) {GPU KV};
      \node[intro weights] (weight receiver) at (1.05,0.76) {Partial weights};
      \node[intro weights] (weight source) at (7.25,0.76) {Partial weights};
      \node[intro text,draw=CacheCollective,fill=CacheCollective!10,
            minimum width=4.15cm,minimum height=0.58cm] (planner) at (4.15,2.21)
        {\textbf{Distributed KV eviction}\\Considers both replicas' GPU caches};
      \draw[intro control] (planner.west) -| (1.05,1.9);
      \draw[intro control] (planner.east) -| (7.25,1.9);
      \draw[intro data] (source.west) -- (receiver.east);
      \draw[intro weight data] (weight source.west) -- (weight receiver.east);
      \foreach \chunkcenter in {3.05,3.6,4.15,4.7,5.25} {
        \draw[draw=CacheTransfer,fill=CacheTransfer!25,line width=0.6pt]
          (\chunkcenter-0.16,1.14) rectangle (\chunkcenter+0.16,1.34);
        \draw[draw=CacheIndex!85!black,fill=CacheIndex!25,line width=0.6pt]
          (\chunkcenter-0.16,0.66) rectangle (\chunkcenter+0.16,0.86);
      }
      \node[intro head,text=CacheTransfer!85!black] at (4.15,1.52) {KV fetch};
      \node[intro head,text=CacheIndex!85!black] at (4.15,1.0) {Layer-weight fetch};
      \node[intro head,font=\sffamily\fontsize{7}{8}\selectfont\bfseries]
        at (4.15,.24)
        {\textcolor{CacheCollective!85!black}{Deadline-aware chunking}};
      \draw[intro arrow,draw=CacheCollective,dashed] (4.15,.38) -- (4.15,.66);
    \end{tikzpicture}
    \caption{\sys{}}
    \label{fig:intro-distributed-cache}
  \end{subfigure}
  \caption{\textbf{\sys{} enables
efficient inference in large scale-up domains.}
  (a) Native engines retain model weights and evict KV independently.
  (b) Offloading/pooling-based deployments retain KV in a shared slower tier while
  GPU eviction remains local.
  (c) \sys{} coordinates KV eviction across model replicas, proposes deadline-aware chunking to interleave transfers, and enables layerwise weight fetching across model replicas.}
  \label{fig:intro-cache-management}
\end{figure}

\section{Introduction}
\label{sec:introduction}

Production LLM services deploy many serving replicas of the same model, where each replica executes a complete model and can span multiple
GPUs with various TP, EP, SP degrees.
For example, AIBrix reports a production model workload that typically runs across hundreds of serving replicas and exceeds 1,000 replicas at peak~\cite{aibrix-production}.
Moonshot AI's Kimi service deploys Mooncake across thousands of
nodes, processing over 100 billion tokens daily~\cite{mooncake}.
\looseness=-1 Each replica caches computed states (e.g. key-value (KV) tensors, recurrent checkpoints for linear layers), which let a later request avoid repeating \emph{prefill}~\cite{sglang,mooncake}.

\begin{figure}[t]
  \centering
  \begin{subfigure}[t]{.49\columnwidth}
    \centering
    \includegraphics[width=\linewidth,trim=0 15 0 0,clip]{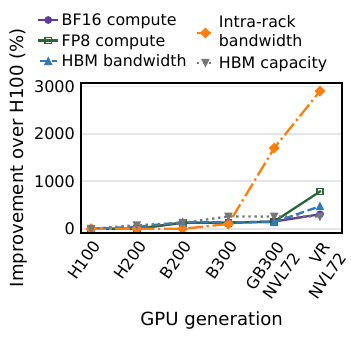}
    \caption{GPU resource growth.}
    \label{fig:gpu-generations}
  \end{subfigure}\hfill
  \begin{subfigure}[t]{.49\columnwidth}
    \centering
    \includegraphics[width=\linewidth,trim=0 15 0 0,clip]{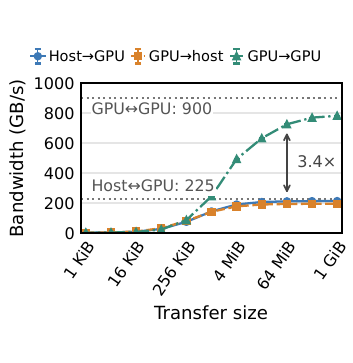}
    \caption{Rack-scale bandwidth.}
    \label{fig:transfer-granularity}
  \end{subfigure}
  \caption{\textbf{Rack-scale bandwidth.}
  (a) Per-GPU improvements over H100.
  (b) Dotted lines mark advertised per-direction limits: host--GPU
  225~GB/s and GPU--GPU 900~GB/s~\cite{nvidia-grace-blackwell-interconnect,nvidia-grace-c2c-ports}.}%
  \label{fig:rack-scale-bandwidth}
\end{figure}

Rack-scale scale-up domains (e.g.
NVIDIA's NVL72~\cite{nvidia-gb300} and AMD's Helios~\cite{amd-helios}) are increasingly the \textit{de facto} deployment for these
services, which expand high-bandwidth GPU
connectivity from eight-GPU servers to 72- or even 576-GPU racks,
allowing multiple
serving replicas to share the
fabric.
Large scale-up domains bring two trends, which warrant a new design of the inference stack. First,
the increase in inter-GPU bandwidth has significantly outpaced memory capacity%
: cross-GPU bandwidth (from 8 to 72 GPUs) has increased by $17 \times$ from H100 with RDMA~\cite{nvidia-dgx-h100-h200-specs} to GB300 NVL72, whereas other resources, such as compute and HBM capacity (\figref{fig:gpu-generations}), have increased by $2$--$3\times$. Second, even the largest models now fit in a fraction of a rack. For example, Kimi K3, one of the largest open-weight models with 2.8T parameters, can be served on 8 GB300 GPUs. Baseten and CoreWeave report deployments where a single rack fits 9 Kimi K3 replicas~\cite{baseten-kimi-k3,coreweave-kimi-k3}.
Unfortunately, existing inference
engines in large scale-up domains are bottlenecked by HBM capacity while leaving
scale-up
bandwidth
underutilized (\S\ref{ssec:large-scale-bandwidth}).%

We argue that inference engines in large scale-up domains should be actively
\textit{pooling GPU memory and deduplicating states at rack scale}. This is
enabled by the idle and fast scale-up interconnect.
For example, when multiple replicas share one large scale-up domain, identical weight copies and duplicated cache occupy memory.
Selectively replacing these copies with peer-GPU fetching enables the inference engine to significantly improve memory efficiency, which leads to a higher cache hit rate and larger batch size (\figref{fig:intro-cache-management}).

\looseness=-1 Pooling GPU memory at rack scale introduces three challenges. First, existing inference engines use replica-local eviction, which can ignore duplicate states stored in other replicas, wasting memory while evicting the only copy of an otherwise reusable prefix. Making replica-aware eviction decisions is non-trivial%
: a replica cannot tell locally whether peer replicas' cached states let a prefix avoid recomputation, and hybrid attention requires both KV and a checkpoint at the resume position, which can reside on different  replicas.  Second, fetching state across replicas interferes with each replica's own serving. A fetch must keep its source state from being evicted and reserve memory at the destination, and these memory holds can delay unrelated requests at either replica. The scale-up domain also lacks a mechanism to manage concurrent
communication, unlike the scale-out domain (e.g., traffic QoS in RDMA)%
~\cite{scaleup-contention-hotnets26,scaleup-frontier-hotnets26}%
: a large weight copy can delay a small KV fetch queued on the same copy engine, and an outstanding fetch can disrupt a latency-sensitive prefill or decode collective. Third, weight fetching can stall model execution when its latency cannot be hidden behind computation, especially during decode or when large cache hits leave little prefill computation to overlap.%

We present \sys{}, an inference engine targeting large scale-up domains (e.g. NVL72).
\sys{} introduces three designs.
First, to make eviction replica-aware, \sys{} tracks \emph{distributed reuse boundaries}, the prefix positions whose required state together  remains available \textit{across replicas}, and evicts the copies whose removal causes the least recomputation, weighted by how often each prefix is reused, per byte freed. Second, to fetch state across replicas without disrupting local requests, \sys{} uses \emph{distributed reference counting}: the destination replica requests the \textit{remote} source replica to pin states
while the destination reserves space for the duration of a fetch, and either replica can revoke a stalled fetch to release its memory. \sys{} also uses \emph{deadline-aware chunking}: it tracks when each transfer can start and when its data is needed, chunks and interleaves weight and KV transfers accordingly, and defers copies around latency-sensitive collectives. Third, to avoid weight stalls, \sys{} uses \emph{asymmetric weights}: decode replicas retain all model weights, while prefill replicas retain a subset and fetch missing layers from peers, overlapping each fetch with computation on earlier layers. When too little computation remains to hide a fetch, \sys{} additionally routes these tokens to compute based on \textit{expected stall time waiting for weights}.
\sys{} is built from scratch in C++ with thread-based GPU management and static GPU memory allocation for the highest efficiency.%

We evaluate \sys{} on a GB200 rack  and a GB300 rack serving multiple replicas of four frontier MoE models. We compare it against vLLM~\cite{vllm} with LMCache~\cite{lmcache}, Mooncake~\cite{mooncake} or host offloading~\cite{vllm-connector-api} and against SGLang~\cite{sglang} with HiCache and Strata~\cite{sglang-hicache-design,strata}, giving every system 125~GB of host memory per  GPU~\cite{mooncake}. On NarrativeQA, \sys{} keeps a 96--99\% prompt hit ratio, versus 35--71\% for SGLang and 27--54\% for vLLM with host offloading.
On the GB200 rack, \sys{} reaches 5.5--6.5$\times$ the peak throughput of the best baseline on NarrativeQA with DeepSeek-V3.2 and GLM-5.3, and $3.5\times$ on SWE-bench Pro agent traces with GLM-5.3. On the GB300 rack, it reaches about $2.5\times$ the peak throughput of the best baseline on NarrativeQA with Qwen3.8.
We will open-source \sys{} upon acceptance.

\section{Background and Motivation}
\label{sec:background}

We first
show that rack-scale bandwidth has grown
faster than other GPU resources, such as compute and HBM capacity (\S\ref{ssec:large-scale-bandwidth}). GPU memory is constrained yet bandwidth remains underutilized.
Existing inference engines, however, still manage GPU memory within each replica: each replica evicts cached state based on its own memory pressure, offloads KV cache to slower host memory or SSD, and keeps a full copy of the model weights
(\S\ref{sec:replica-local-cache}) across replicas. We then discuss the opportunities of pooling GPU memory across replicas (\S\ref{sec:motivation-examples}) and
its challenges (\S\ref{sec:challenge-cross-replica}).%

\subsection{The emerging large scale-up domain}
\label{ssec:large-scale-bandwidth}
\paragraph{Larger scale-up domains connect multiple serving replicas.}
A scale-up domain is a group of GPUs connected by a high-speed interconnect such as NVLink, typically within a server or a rack, so that each GPU can directly access its peers' memory. A scale-out network connects many such domains across a datacenter through relatively slower networking such as
RDMA~\cite{uccl-tran}.
Recent systems extend the
scale-up domain beyond an individual server (previously only 8 GPUs).
For example, NVIDIA's GB300 NVL72 connects 72 GPUs across multiple trays within a single NVLink domain~\cite{nvidia-gb300}.
A serving replica usually does not need to occupy the entire NVL72, allowing multiple replicas to share the same scale-up domain.
For example, one NVL72 rack can hold nine eight-GPU Kimi K3 replicas~\cite{baseten-kimi-k3}.
Each replica holds a complete model and its own KV cache, and a router assigns requests among replicas~\cite{coreweave-kimi-k3}.
Furthermore, scale-up domains
keep growing: planned Rubin Ultra systems connect 144 to 576 GPUs in one NVLink domain under the same rack~\cite{nvidia-vera-rubin-pod}.
An alternative is to run one replica across the entire rack (e.g., Wide-EP~\cite{uep}). Such an approach relies on high load to stay efficient~\cite{deepseek-serving} and can suffer from load imbalance~\cite{nvidia-wide-ep,least-loaded-ep} and larger failure domains~\cite{anyscale-wide-ep-fault,eep-fault}.
As scale-up domains grow bigger (e.g. up to 576 GPUs), we expect multi-replica deployment to be the norm in large scale-up domains.
We discuss and evaluate alternative deployments in \S\ref{ssec:other-deployment}.

\begin{figure}[!t]
  \centering
  \captionsetup[subfigure]{skip=0pt}
  \begin{subfigure}[t]{.49\columnwidth}
    \centering
    \includegraphics[width=\linewidth]{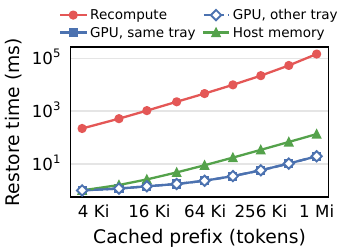}
    \caption{Time to restore the prefix.
    }
    \label{fig:fetch-vs-recompute-time}
  \end{subfigure}\hfill
  \begin{subfigure}[t]{.49\columnwidth}
    \centering
    \includegraphics[width=\linewidth]{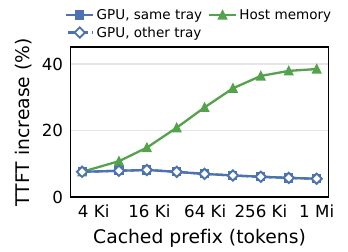}
    \caption{TTFT increase (\%) compared to local hit.%
    }
    \label{fig:fetch-vs-recompute-ttft}
  \end{subfigure}
  \caption{\textbf{Recomputing versus fetching a cached prefix for Kimi K3
  served by vLLM on one GB300 tray.}
  (a)~Recomputation time compared to fetching from a different GPU of the same tray, different tray or host memory.
  (b)~Increase in TTFT over a local cache hit.}%
  \label{fig:fetch-vs-recompute}
\end{figure}

\begin{figure}[!t]
  \centering
  \captionsetup[subfigure]{skip=0pt}
  \begin{subfigure}[t]{.49\columnwidth}
    \centering
    \includegraphics[width=\linewidth]{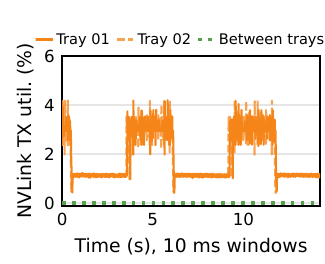}
    \caption{10\,ms averages over 14\,s}
    \label{fig:nvlink-utilization-average}
  \end{subfigure}\hfill
  \begin{subfigure}[t]{.49\columnwidth}
    \centering
    \includegraphics[width=\linewidth]{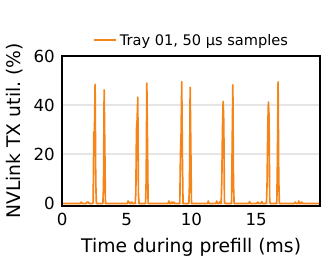}
    \caption{50~$\mu$s samples over 20\,ms}
    \label{fig:nvlink-utilization-prefill}
  \end{subfigure}
  \caption{\textbf{NVLink bandwidth utilization of two vLLM replicas serving
  Kimi K3 on two GB300 trays.}
Each tray runs one replica.%
  }

  \label{fig:nvlink-utilization}
\end{figure}

\paragraph{%
High-bandwidth interconnects remain underutilized.}
Rack-scale interconnects connect
serving replicas within a rack at a higher per-GPU bandwidth than the cross-node RDMA configurations in earlier systems.
As discussed in \S\ref{sec:introduction}, the increase in rack-scale bandwidth \textit{far} outpaces improvements in memory capacity.
As a result, existing
inference engines often
find HBM capacity bottlenecked yet rack-scale bandwidth underutilized
(Figure~\ref{fig:nvlink-utilization}).
Fetching cached state from another GPU is far cheaper than recomputation or fetching from host memory. For a 128K-token prefix, recomputation takes 10\,s, whereas copying the state takes 3.5\,ms from another GPU and 17.7\,ms from host memory (Figure~\ref{fig:fetch-vs-recompute}).%

\begin{figure}[t]
  \centering
  \captionsetup[subfigure]{skip=0pt}
  \includegraphics[scale=.83,trim=8bp 7.5bp 8bp 5.5bp,clip]{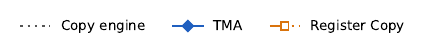}\par
  \begin{subfigure}[t]{.49\columnwidth}
    \centering
    \includegraphics[width=\linewidth]{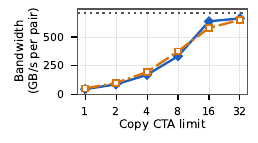}
    \caption{Sender: transfer bandwidth.}
    \label{fig:tma-copy-sender-bandwidth}
  \end{subfigure}\hfill
  \begin{subfigure}[t]{.49\columnwidth}
    \centering
    \includegraphics[width=\linewidth]{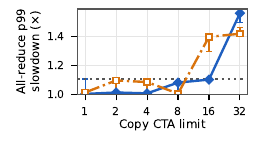}
    \caption{Sender: all-reduce slowdown.}
    \label{fig:tma-copy-sender-slowdown}
  \end{subfigure}
  \caption{\textbf{Comparison of copy engine, TMA, and register copy}.
    Interference is measured when these transfers compete with NCCL all-reduce (128\,KiB BF16/rank,
    50\,$\mu$s gaps). Copy engine uses \texttt{cudaMemcpyBatchAsync}.
    Register copy uses
    1,024 threads/CTA, each moving eight 16-byte vectors.
    }%
  \label{fig:tma-copy-contention}
\end{figure}

\paragraph{SM-free communication with copy engines.}
\label{sec:background-copy-engines}
Recent communication libraries and GPU kernel designs increasingly use copy engines to move data without streaming multiprocessors (SMs)~\cite{nvidia-nccl-copy-engines, tilelink, feplb, quack-all-gather-gemm}. Copy engines use dedicated DMA hardware, whereas SM copy kernels and Tensor Memory Accelerator (TMA)-assisted kernels require SM resources, including resident thread blocks and shared memory~\cite{nvidia-nccl-copy-engines,nvidia-hopper-tma,mkernel}, potentially competing with compute kernels for resources.
While copy engines still share HBM and link bandwidth
with inference, they significantly lower interference with compute.
Figure~\ref{fig:tma-copy-contention}
compares transfer bandwidth and
all-reduce slowdown for TMA, register copies%
, and copy engines
on a B300 node.
To approach similar bandwidth to that of the copy engine, TMA requires 32 CTAs (or SMs) and slows concurrent traffic (such as all-reduce) by up to 1.5$\times$.
\looseness=-1
However, using copy engines is not without its issues: a copy engine \textit{serializes transfers}, so a small transfer (e.g. KV cache) can be queued behind a large transfer (e.g. model weights)
(\secref{sec:scaleup-interference}).

\subsection{Existing engines manage  memory locally within a single replica}
\label{sec:replica-local-cache}

\paragraph{Existing engines manage and reclaim GPU memory locally.}
Inference engines such as vLLM, SGLang, and TensorRT-LLM all trigger
GPU KV-cache eviction in response to \emph{local memory pressure}.
vLLM evicts unused KV blocks in least-recently-used (LRU) order;
SGLang defaults to LRU over
radix-tree leaves; TensorRT-LLM
uses priority-based LRU~\cite{vllm-prefix-eviction,sglang-radix-eviction,trtllm-kv-eviction}.
These inference engines do not consider whether another replica holds a copy of the KV state when making cache eviction decisions.

\paragraph{%
Prior offloading work relies on slower storage tiers.}
Offloading-based systems~\cite{sglang-hicache-design, strata} extend cache capacity beyond GPUs
through host DRAM, SSDs, or remote storage. For example, Mooncake pools DRAM and
SSD with a global KV directory~\cite{mooncake}. LMCache supports disk and remote storage~\cite{lmcache}. HiSparse keeps sparse-attention KV in host memory and copies the selected rows into a small GPU buffer~\cite{vllm-hisparse}.
However, a load from a backing store (e.g. from host memory%
) is much slower than fetching from another engine's GPU memory.
Even with NVLink-C2C, the bandwidth in GB200/GB300 is still significantly lower ($3.4\times$)
than GPU-GPU bandwidth (Figure~\ref{fig:transfer-granularity}).
\looseness=-1 While we view offloading-based approaches as orthogonal, \sys{} supports offloading and we compare against them in \S\ref{sec:eval-questions}.

\label{sec:motivation-examples}
\label{sec:peer-dependent-eviction}

\begin{figure}[!t]
\centering
\captionsetup[subfigure]{skip=0pt}
\begin{subfigure}[t]{0.6\columnwidth}
  \centering
  \includegraphics[height=1.156in]{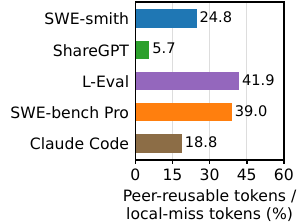}
  \caption{Local misses reusable from the peer}\label{fig:cpu-eviction-prefill}
\end{subfigure}\hfill
\begin{subfigure}[t]{0.34\columnwidth}
  \centering
  \includegraphics[height=1.156in]{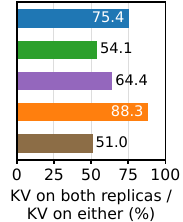}
  \caption{KV on both replicas}\label{fig:cpu-eviction-duplicates}
\end{subfigure}
\caption{\textbf{GPU cache opportunities across two replicas.}
Two K3 TP8/EP8 replicas in GB200 NVL16. The workloads are SWE-smith agent trajectories~\cite{swesmith-trajectories}, ShareGPT conversations~\cite{sharegpt-split}, L-Eval long-document question answering~\cite{leval},
SWE-bench Pro Codex agent traces~\cite{codex-swebenchpro-traces,swe-bench-pro} and Claude Code agent traces~\cite{cc-traces-weka}.}%
\label{fig:cpu-eviction}
\end{figure}

\begin{figure*}[!t]
  \centering
  \newcommand{\contentionpanel}[2]{%
    \makebox[\linewidth][l]{%
      \rlap{#1}%
      \includegraphics[page=#2,width=\linewidth]{figures/gb300-contention-motivation-new-legend.pdf}}}
  \begin{subfigure}[t]{0.24\textwidth}\centering
    \contentionpanel{\includegraphics[width=\linewidth]{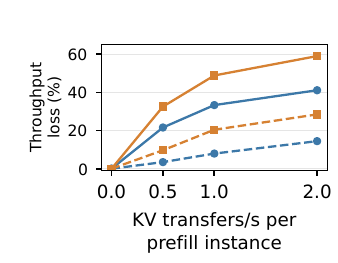}}{1}
    \caption{Decode with incoming KV}
    \label{fig:gb300-contention-new-decode}
    \label{fig:gb300-contention-decode}
  \end{subfigure}\hfill
  \begin{subfigure}[t]{0.24\textwidth}\centering
    \contentionpanel{\includegraphics[width=\linewidth]{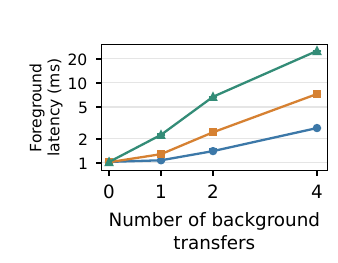}}{2}
    \caption{$D$ pulls from all sources}
    \label{fig:gb300-contention-new-receiver-pull}
    \label{fig:gb300-contention-receiver}
  \end{subfigure}\hfill
  \begin{subfigure}[t]{0.24\textwidth}\centering
    \contentionpanel{\includegraphics[width=\linewidth]{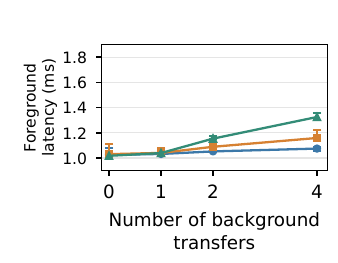}}{2}
    \caption{Receivers pull from $P_0$}
    \label{fig:gb300-contention-new-source-pull}
    \label{fig:gb300-contention-source}
  \end{subfigure}\hfill
  \begin{subfigure}[t]{0.24\textwidth}\centering
    \contentionpanel{\includegraphics[width=\linewidth]{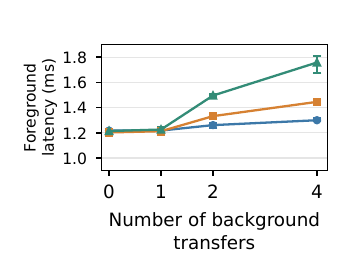}}{2}
    \caption{All sources push to $D$}
    \label{fig:gb300-contention-new-receiver-push}
  \end{subfigure}
  \caption{\textbf{Cross-replica transfers interfere with serving and other transfers.}
  (a)~vLLM generates eight responses while receiving prefill KV.
  Markers indicate the number of prefill instances; line styles indicate tokens per KV block.
  (b--d)~A foreground KV transfer from prefill $P_0$ to decoder $D$ (192~MiB per GPU) is scheduled every 5~ms.
  In (b,d), background data flow from $P_1$ and $P_2$ to $D$; in (c), from $P_0$ to $P_1$ and $P_2$.}%
  \label{fig:gb300-contention-motivation-new}
  \label{fig:gb300-contention-motivation}
\end{figure*}

\paragraph{%
Opportunity: pooling and deduplicating GPU memory across the rack.}%
Because existing inference engines manage each replica's memory independently, a rack stores redundant states.
Cached KV could be duplicated: with vLLM's default load balancing and a 16~GB/GPU cache, 51--88\% of distinct retained KV tokens have copies on both replicas, while peers hold 6--42\% of the prompt tokens that a replica misses and recomputes (Figure~\ref{fig:cpu-eviction}).
This duplication arises because load-balanced routing~\cite{vllm-data-parallel} spreads requests across replicas. Session- and prefix-aware routers~\cite{sglang-router,preble} reduce it, but they can therefore send requests to a replica that already has a queue, causing load imbalance (trade-off discussed in  Supp.~Figure~\ref{fig:routing-imbalance}).
Furthermore, model weights are duplicated in every replica. Pooling GPU memory across replicas and deduplicating these states frees more memory for caching.

\label{sec:transfer-replay-costs}
\label{sec:background-peer-access}

\subsection{Challenges of rack-scale memory pooling}
\label{sec:challenge-cross-replica}
\label{sec:scaleup-interference}
\label{sec:gb300-32-replay}
\paragraph{Replica-local eviction destroys reusable prefixes; directly reading remote state with a global prefix tree is slow.}%

Local, recency-based eviction policies~\cite{sglang-unified-eviction,lmdeploy-checkpoint-eviction,trtllm-kv-eviction}, while often the default, can destroy reusable prefixes when considered across replicas.
Each replica evicts based only on its own cache, so it may delete the only copy of a prefix in the rack while another replica keeps a duplicate of a different, less useful one.
Sharing a global prefix tree in the rack is also impractical. Such a global tree would store each prefix once and have replicas access it from the GPU that holds it. However, decode re-reads the full KV state at every step, and reading it from a remote GPU over NVLink is significantly slower than reading local HBM. State must therefore be copied into local HBM before use.
Replica-aware eviction, as we will show in \S\ref{ssec:replica-aware-eviction-policy}, requires redesigns and additional coordination.

\paragraph{State fetching can disrupt inference scheduling.}
Outstanding fetches can delay local request admission by holding
memory at their source and destination
replicas.
For example, vLLM's asynchronous KV-load path allocates destination blocks before placing the receiving request in a waiting state~\cite{vllm-native-admission}.
Transfer handling also runs on the CPU thread that schedules and launches model steps, so it can delay inference.
For example, vLLM and SGLang advance batches through a thread performing engine event loops~\cite{vllm-engine-loop,sglang-scheduler}.
In Figure~\ref{fig:gb300-contention-decode}, vLLM serves Qwen3-30B on three
replicas%
. Incoming KV transfers can cut decode throughput by up to 59\%. With small KV blocks, each handoff becomes many small copies, which vLLM submits from the
thread that launches the decoder's
kernels, leaving the GPU idle between them.

\paragraph{%
Concurrent transfers can cause either serialization or bandwidth contention.}

KV fetches can wait behind large transfers even when they use SM-free communication with copy engine (\S\ref{ssec:large-scale-bandwidth}). This is because transfers sharing the copy engine serialize, and a running copy
cannot be preempted to serve a later
fetch~\cite{gpusync,cuda-async-execution}.
With four 12~GB background transfers per burst, foreground latency
rises from 1.03 to 25.04~ms
(24$\times$)
when the decoder pulls all transfers
(%
Figure~\ref{fig:gb300-contention-new-receiver-pull}).
Even when the copies overlap instead of serializing, because each source pushes its own transfers
(%
Figure~\ref{fig:gb300-contention-new-receiver-push}%
) or each receiver pulls from the same source
(%
Figure~\ref{fig:gb300-contention-new-source-pull}), transfer latency still rises by 30--45\%.
\looseness=-1 These issues motivate newer designs to manage
communication in large scale-up domains.

\section{\sys: Pooling memory at rack scale}
\label{sec:design}

\begin{figure}[t]
  \centering
  \includegraphics[width=\columnwidth]{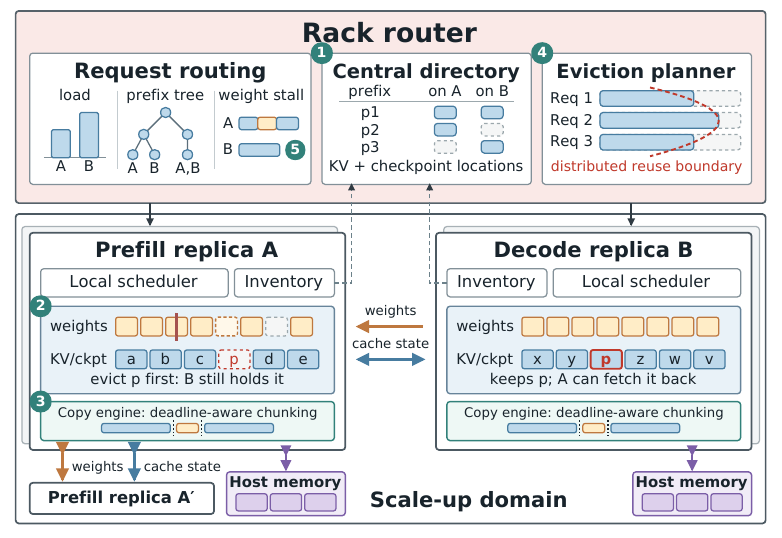}
  \caption{\textbf{\sys{} architecture%
  }. The
  router tracks
  cached
  state and plans eviction; replicas exchange state and
  weights
  via
  copy engines.
  }
  \label{fig:system-architecture}
\end{figure}

We now present the design of \sys{}.
\looseness=-1 \S\ref{sec:design-retention} explains how one replica fetches cached state and weights from another. \sys{} uses \emph{distributed reference counting} so that neither replica frees memory in the middle of a fetch, and \emph{deadline-aware chunking} to limit interference among concurrent transfers and with inference%
. \S\ref{ssec:replica-aware-eviction-policy} then makes eviction replica-aware: \sys{} deletes the copies whose removal causes the least extra prefill per byte freed, taking into account the state that other replicas still hold. Finally, \S\ref{ssec:weight-fetching} lets prefill replicas store different
subsets of the model's weights and fetch the remaining layers from other replicas.
To avoid stalls, \sys{} routes tail tokens (with little compute)
to full- or partial-weight replicas based on expected weight stall.

\looseness=2
\looseness=-1 We show \sys{}'s design in Figure~\ref{fig:system-architecture}.
The figure follows one request whose prefix
is cached across replicas.
A
process in one tray
(termed ``rack router'')  handles load balancing.
\archstep{1}
Each replica exposes an \textit{inventory}, a data structure containing metadata on token prefixes, attention-KV pages,
and recurrent checkpoints (in hybrid attention) it currently retains.
A background thread at the
rack router periodically collects replica-level inventories from replicas and maintains a metadata
index mapping reusable state to the replicas that report holding it.
Prefix $p$'s KV is on A and its checkpoint (CP) on B, so A fetches only the checkpoint from B, after both replicas pin and reserve memory for the copy (\S\ref{sec:design-retention}).
\archstep{2} A keeps only part of the model's layers and fetches the rest from B while it computes the earlier layers (\S\ref{ssec:weight-fetching}). \archstep{3} A's copy engine moves this state together with the layer weights A does not store, ordering and chunking the copies so that each finishes before the computation that needs it.
\archstep{4} When a replica needs memory,
the replica deletes the copies that cost the least extra prefill per byte freed (\S\ref{ssec:replica-aware-eviction-policy}). Similar to existing cache-aware routers~\cite{sglang-router,preble}, the router routes each request by replica load and by which replicas
hold
its
prefix. \archstep{5}
\sys{}
additionally
accounts for
weight-fetch stalls (\S\ref{ssec:weight-fetching}) when routing requests.
\sys{} also supports host-memory offloading (\S\ref{sec:implementation}), accounting for states there during eviction.

\subsection[Fetching and scheduling transfers]{%
Fetching and scheduling transfers}%
\label{sec:design-retention}
\label{sec:design-records}
\label{sec:design-gate}
\label{ssec:minimize-comm-interference-on-scheduling}
\label{sec:design-overlap}
\label{sec:design-routing}

\sys{} allows one replica (the \emph{destination}) to fetch cached states from another replica (the \emph{source}) while both continue serving their own requests.
\looseness=-1 Different from host memory offloading~\cite{infinite-llm, pie, adaoffload}, state fetching across replicas can happen concurrently with cache eviction at either replica as well as ongoing replica-local computation and communication (such as overlapping with a latency-sensitive collective). The former can create memory pressure as either replica is serving local requests; the latter can lead to head-of-line blocking and contention when two transfers collide.
Because of this, \sys{} introduces two designs: distributed reference counting and deadline-aware chunked communication.%

\paragraph{Distributed reference counting.}
Inference engines already reference-count cached blocks, but only \textit{locally}: a block's count reflects active requests, and its scheduler frees the block once the count reaches zero~\cite{vllm-prefix-eviction, sglang-radix-eviction}. The same holds for prefill--decode disaggregation: existing systems hand one in-flight request's KV from a prefill instance to a decode instance~\cite{distserve,mooncake}, and the prefill side simply holds those blocks until the decode side confirms receipt.
\sys{}'s replicas have to coordinate reference counting across replicas.
In \sys{}, fetched state is instead cached state that any replica may read at any time while its owner keeps admitting and evicting requests, so its count must include readers on other replicas. \sys{} introduces distributed reference counting,  allowing
one replica to increment the reference count of a memory region on a different replica.
The protocol requires both a source pin and a destination reservation. A \emph{source pin} initiated by the source replica protects cached state during a remote read;
a \emph{destination reservation} initiated by the destination replica sets aside space for the incoming copy.

To mitigate failures and stragglers, \sys{} additionally introduces a revocation protocol. A stalled state fetch can hold a memory region at the source or destination replica for an unbounded time, creating memory pressure there or even preventing that replica from admitting new requests.
Revocation does two things. First, the revoking (or revoked) replica stops submitting new copies for that fetch until its local memory pressure subsides and its waiting requests finish. Second, it clears the fetch's reference count on the pinned or reserved pages, freeing them.
We defer discussions to Supp.~\S\ref{sec:eval-revocation}.%

\begin{table*}[t]
  \centering
  \begingroup
  \footnotesize
  \setlength{\tabcolsep}{4pt}
  \newcommand{\trafficrow}[3]{#1 & #2 & #3 \\}
  \begin{tabular}{@{}>{\raggedright\arraybackslash}p{.24\textwidth}
                       >{\raggedright\arraybackslash}p{.35\textwidth}
                       >{\raggedright\arraybackslash}p{\dimexpr.41\textwidth-4\tabcolsep\relax}@{}}
    \toprule
    \textbf{Traffic} & \textbf{Readiness} & \textbf{Deadline} \\
    \midrule
    \trafficrow{TP / SP collectives}{Each GPU has its partial attention or MLP output.}{The next block (attention or MLP) starts.}
    \addlinespace[2pt]
    \trafficrow{EP dispatch / combine}{Tokens assigned (dispatch); experts finish (combine).}{Experts start (dispatch); the next layer starts (combine).}
    \addlinespace[2pt]
    \trafficrow{PP activations}{The pipeline stage finishes its forward pass.}{The next pipeline stage starts its forward pass.}
    \midrule
    \trafficrow{Cross-replica prefix KV fetch}{The request's prefix is found on another replica.}{The request starts prefill (if queued: the current pass ends).}
    \addlinespace[2pt]
    \trafficrow{KV handoff (P$\to$D)}{The prefill replica finishes the request's prompt.}{The next decode step with a free slot (deferred if full).}
    \addlinespace[2pt]
    \trafficrow{Layer weights (partial replicas)}{An earlier fetched layer has executed, freeing a buffer.}{The layer executes.}
    \bottomrule
  \end{tabular}
  \endgroup
  \caption{\textbf{Communication traffic in \sys{}.} We list the readiness and deadlines of each type of transfer. The table is non-exhaustive. }
  \label{tab:serving-traffic}
\end{table*}

\paragraph{Deadline-aware chunking to schedule concurrent communication.}
Scale-up interconnects have no traffic management: copy-engine transfers run first-come-first-served and cannot be preempted, unlike the scale-out domain with its mechanisms to ensure QoS or traffic priorities (\S\ref{ssec:large-scale-bandwidth}). Existing engines therefore let KV, weight, and collective traffic collide, so a large weight copy can delay a small, urgent KV transfer or a collective on the critical path. \sys{} instead schedules this traffic explicitly.
While we introduce the policies of cache fetching and weight fetching in \S\ref{ssec:replica-aware-eviction-policy} and \S\ref{ssec:weight-fetching} respectively, this subsection discusses the system design that mitigates communication contention in the scale-up domain.%

\looseness=-1 Concurrent transfers are scheduled based on \textit{transfer readiness} and \textit{transfer deadlines} (Table~\ref{tab:serving-traffic}). The transfer readiness records when the transfer can be initiated. For example, when a new request is added to the scheduler queue, its required prefix states, if present on other replicas, can start being fetched. Transfer deadlines measure when the transfer needs to be finished. For example, a weight fetch only needs to finish before computation needs it.
A transfer has \textit{slack} if, enqueued now, it would finish before its deadline. \sys{} schedules transfers so that none finishes after its deadline, minimizing exposed communication.%

\begin{figure}[!t]
  \centering
  \captionsetup[subfigure]{position=bottom,skip=2pt}
  \includegraphics{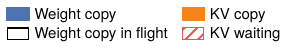}\par
  \nointerlineskip
  \begin{subfigure}[t]{.45\linewidth}
    \centering
    \includegraphics[width=\linewidth]{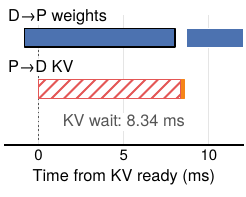}
    \caption{Unchunked transfer}%
    \label{fig:deadline-chunking-weight-first}
  \end{subfigure}\hfill%
  \begin{subfigure}[t]{.45\linewidth}
    \centering
    \includegraphics[width=\linewidth]{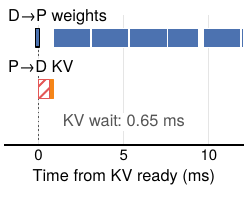}
    \caption{Deadline-aware chunking}
    \label{fig:deadline-chunking-interleaved}
  \end{subfigure}
  \caption{\textbf{Weight fetching can block KV fetching.} Prefill pulling model weights from decode collides with prefill pushing KV states to decode.
  (a)~Each layer is one 4.3~GB copy; the KV waits 8.34~ms for the copy in flight
  to finish.
  (b)~The weight copy is chunked and the KV is issued after the small weight piece in flight; of its 0.65~ms wait, 0.57~ms is CPU time spent issuing the copy.
      }
  \label{fig:deadline-chunking}
\end{figure}

\paragraph{Chunking transfers into time slices.}
Deadline-aware chunking treats each transfer chunk as a
non-preemptive \emph{time slice} on the copy engine (\S\ref{ssec:large-scale-bandwidth}).
\sys{} chunks a low-priority transfer at another
transfer's predicted ready time. If that transfer has more slack from its deadline compared to the current transfer, the current transfer will be scheduled to go first, and vice versa.
\looseness=-1 Chunking reduces transfer interference at the cost of CPU submission overhead: smaller chunks allow a waiting KV or weight transfer to start sooner, but each additional chunk requires preparation, submission, and completion tracking. Supp.~\S\ref{sec:eval-chunk-cost} measures this cost.

\begin{figure}[!t]
  \centering
  \captionsetup[subfigure]{position=bottom,skip=2pt}
  \includegraphics[width=\linewidth]{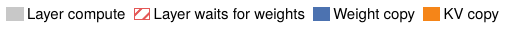}\par
  \nointerlineskip
  \begin{subfigure}[t]{.45\linewidth}
    \centering
    \includegraphics[width=\linewidth]{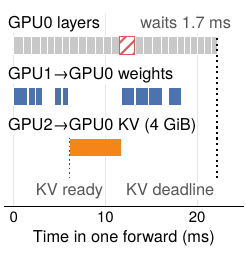}
    \caption{Whole KV copy}
    \label{fig:kv-yield-whole}
  \end{subfigure}\hfill%
  \begin{subfigure}[t]{.45\linewidth}
    \centering
    \includegraphics[width=\linewidth]{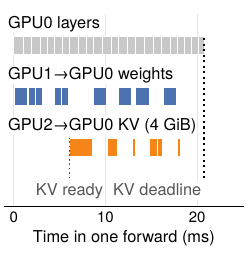}
    \caption{Chunked KV copy}
    \label{fig:kv-yield-yield}
  \end{subfigure}
  \caption{\textbf{KV fetching can block weight fetching.} A 4~GB KV transfer
  contends with 1~GB
  weight fetches.
  (a)~Sent whole, it delays four weight copies and layer~13 waits 1.7~ms. (b)~KV is chunked so each weight transfer can interleave: weight fetching is not stalled, and KV still arrives before its deadline.}
  \label{fig:kv-yield}
\end{figure}

\paragraph{Examples.}
Figure~\ref{fig:deadline-chunking} illustrates the benefit of chunking in preventing transfer stalls.
A large weight transfer can block a concurrent small KV transfer.
A large KV transfer can similarly block weight fetching
(Figure~\ref{fig:kv-yield}).
The size of a KV transfer (e.g. in P/D disaggregation) can be large, especially with long-context workloads (e.g. > 100k tokens).
\sys{} chunks a transfer (e.g. KV transfer) so that
each chunk finishes before a more urgent transfer becomes ready (e.g. weight transfer). A transfer that does not have much slack will be prioritized and issued in a single transfer.%

\begin{figure}[!t]
  \centering
  \captionsetup[subfigure]{position=bottom,skip=2pt}
  \includegraphics{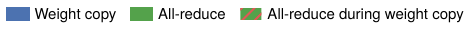}\par
  \nointerlineskip
  \begin{subfigure}[t]{.45\linewidth}
    \centering
    \includegraphics[width=\linewidth]{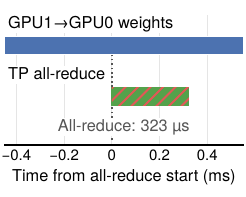}
    \caption{Unchunked weight copy}
    \label{fig:collective-priority-unchunked}
  \end{subfigure}\hfill%
  \begin{subfigure}[t]{.45\linewidth}
    \centering
    \includegraphics[width=\linewidth]{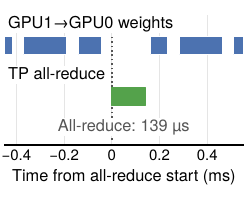}
    \caption{Chunked weight copy}
    \label{fig:collective-priority-chunked}
  \end{subfigure}
  \caption{\textbf{Weight fetching versus all-reduce.} (a)
Weight fetching slows an overlapping all-reduce by $2.3\times$. (b) Chunking weight fetching and not overlapping with all-reduce removes the interference.}%
  \label{fig:collective-priority}
\end{figure}

Latency-sensitive collectives assume higher priority. Collectives such as TP all-reduce and EP dispatch and combine run on SMs and sit on the critical path of every layer, so \sys{} treats them as the highest-priority traffic, with an imminent deadline.
The compute stream marks each upcoming collective, and the scheduler stops starting new copy-engine chunks until it completes.
To illustrate, in Figure~\ref{fig:collective-priority}, an unchunked layer copy overlaps the entire all-reduce, stretching it to 323~$\mu$s;
with chunked transfer,
the all-reduce takes 139~$\mu$s, matching an all-reduce without concurrent copies.

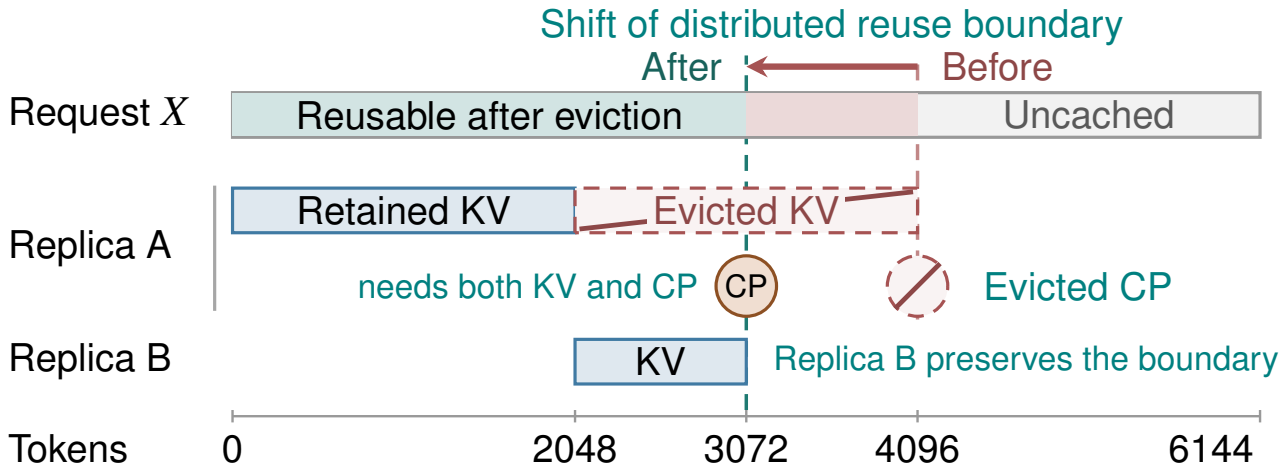
\begin{figure}[t]
  \centering
  \begin{tikzpicture}[x=0.985cm,y=0.82cm,
    every node/.style={font=\sffamily\fontsize{8}{9}\selectfont,
                       inner sep=1pt},
    boundary/.style={densely dashed,line width=0.65pt},
    retained/.style={draw=CacheKV,fill=CacheKV!17,line width=0.6pt}]
    \path[use as bounding box] (0,-0.92) rectangle (8.55,2.85);

    \draw[boundary,CacheTransfer] (5.00,-0.43) -- (5.00,2.43);
    \draw[boundary,CacheReplay!70] (6.15,0.30) -- (6.15,2.43);
    \node[anchor=west] at (0,1.95) {Request $X$};
    \node[anchor=west] at (0,0.875) {Replica A};
    \node[anchor=west] at (0,-0.04) {Replica B};
    \draw[black!35,line width=0.6pt] (1.43,0.37) -- (1.43,1.38);
    \draw[draw=black!40,fill=black!5,line width=0.6pt]
      (1.55,1.77) rectangle (8.45,2.13);
    \fill[CacheTransfer!20] (1.55,1.78) rectangle (5.00,2.12);
    \fill[CacheReplay!22] (5.00,1.78) rectangle (6.15,2.12);
    \node at (3.275,1.95) {Reusable after eviction};
    \node[text=black!65] at (7.30,1.95) {Uncached};

    \draw[-{Stealth[length=4pt,width=4pt]},CacheReplay,line width=1.2pt]
      (6.15,2.34) -- (5.00,2.34);
    \node[anchor=south,text=CacheReplay!85!black] at (5.575,2.46)
      {\textcolor{teal}{Shift of distributed reuse boundary}};
    \node[anchor=east,text=CacheTransfer!80!black] at (4.88,2.34) {After};
    \node[anchor=west,text=CacheReplay!85!black] at (6.27,2.34) {Before};

    \draw[retained] (1.55,1.00) rectangle (3.85,1.36);
    \node at (2.70,1.18) {Retained KV};
    \draw[draw=CacheReplay,fill=CacheReplay!7,densely dashed,line width=0.6pt]
      (3.85,1.00) rectangle (6.15,1.36);
    \draw[strike] (3.88,1.03) -- (6.12,1.33);
    \node[fill=CacheReplay!7,text=CacheReplay!85!black] at (5.00,1.18)
      {Evicted KV};
    \node[ckpt,minimum size=0.40cm] at (5.00,0.57) {CP};
    \node[anchor=east,font=\sffamily\fontsize{7}{8}\selectfont,text=CacheTransfer!80!black]
      at (4.72,0.57) {\textcolor{teal}{needs both KV and CP}};
    \node[circle,draw=CacheReplay,fill=CacheReplay!7,densely dashed,line width=0.6pt,
          minimum size=0.40cm,inner sep=0pt] (ecp) at (6.15,0.57) {};
    \draw[strike] (ecp.south west) -- (ecp.north east);
    \node[anchor=west,text=CacheReplay!85!black] at (6.55,0.57)
      {\textcolor{teal}{Evicted CP}};
    \draw[retained] (3.85,-0.22) rectangle (5.00,0.14);
    \node at (4.425,-0.04) {KV};
    \node[anchor=west,font=\sffamily\fontsize{7}{8}\selectfont,text=CacheKV!85!black] at (5.14,-0.04)
      {\textcolor{teal}{Replica B preserves the boundary}};

    \draw[black!40,line width=0.45pt] (1.55,-0.48) -- (8.45,-0.48);
    \foreach \x/\token in {1.55/0,3.85/2048,5.00/3072,6.15/4096} {
      \draw[black!40,line width=0.45pt] (\x,-0.43) -- (\x,-0.53);
      \node[anchor=north] at (\x,-0.58) {\token};
    }
    \draw[black!40,line width=0.45pt] (8.45,-0.43) -- (8.45,-0.53);
    \node[anchor=north east] at (8.45,-0.58) {6144};
    \node[anchor=west] at (0,-0.74) {Tokens};
  \end{tikzpicture}
  \caption{\textbf{Eviction shifts the distributed reuse  boundary.}
  Reusing a prefix of hybrid-attention request $X$ needs \textit{both}  attention KV and the recurrent checkpoint (CP) at the boundary. In \sys{}, these states can be \textit{cached on different replicas}.
  Neither replica alone can reuse 3k tokens, but together they can.
  In this example, the boundary shifts from 4k to 3k (instead of to 2k in a replica-local scenario). B earlier evicted its 0–2k KV (because of a duplicate on A).%
  }
  \label{fig:distributed-boundary-shift}
\end{figure}

\begin{figure}[t]
  \centering
  \includegraphics[width=.923\linewidth]{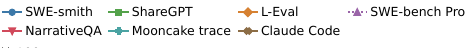}\par
  \begin{subfigure}[t]{.378\linewidth}
    \centering
    \includegraphics[width=\linewidth]{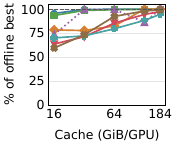}
    \caption{\sys{}.}
    \label{fig:workload-cache-capacity}
    \label{fig:workload-capacity-reuse}
  \end{subfigure}\hfill
  \begin{subfigure}[t]{.301\linewidth}
    \centering
    \includegraphics[width=\linewidth]{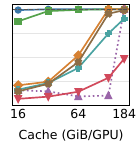}
    \caption{LRU.}
    \label{fig:workload-cache-lru}
  \end{subfigure}\hfill
  \begin{subfigure}[t]{.301\linewidth}
    \centering
    \includegraphics[width=\linewidth]{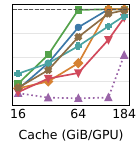}
    \caption{LFU.}
    \label{fig:workload-cache-lfu}
  \end{subfigure}
  \caption{%
  \textbf{Cache reuse across
  seven workloads}. Workloads are discussed in Figure~\ref{fig:cpu-eviction}
  and \S\ref{sec:eval-setup}.
  Token hit ratio of each policy as a percentage of the \textit{best offline search result}, with two replicas.
  Kimi K3 (hybrid KDA and MLA).%
  }
  \label{fig:workload-overview}
\end{figure}

\label{sec:design-end}

\subsection{Managing cached state across replicas}
\label{ssec:replica-aware-eviction-policy}

Given rack-scale memory pooling, each replica's eviction policy should be aware of cached states on other replicas.
\looseness=-1
Existing engines instead evict locally within a replica.%

\paragraph{Distributed reuse boundaries.}
\sys{}
introduces the \emph{distributed reuse boundary}, a token position
at which replicas collectively retain all states (e.g., KV, checkpoint states in hybrid attention) needed to resume a
matching request. The retained copies, denoted $P$, must cover every
layer's requirements at that position for the same token prefix and
model configuration.
Deleting a cached state can move a
request's reuse boundary to an earlier position, or not,
depending on whether other replicas still hold the state.
\looseness=-1 Figure~\ref{fig:distributed-boundary-shift} shows how states on replica B preserve part of the prefix evicted on A.

\paragraph{Handling hybrid attention.}
The boundary shift
depends on which cached states a model needs to resume a prefix, which can differ significantly across model architectures.
Take recent hybrid-attention models, for example: Kimi
needs MLA KV and KDA
checkpoints at
the resume position~\cite{kimi-linear}.
Qwen3.5 likewise needs full-attention KV and Gated DeltaNet
(GDN) recurrent and convolution states at the resume
position~\cite{qwen35-model,qwen35-hf-cache}.
\sys{} places a reuse boundary only where the replicas together hold every state the model needs there,
assembling the distributed reuse boundary from states held on several replicas
(Figure~\ref{fig:distributed-boundary-shift}).
For example, a checkpoint without the matching KV at the prefix position can be safely evicted
without shifting the reuse boundary.
KV states together with a matching checkpoint at another replica or host memory can be combined to form the reuse boundary.%

\paragraph{Eviction decision based on cost per byte.}
When a replica needs memory, \sys{} evicts the copies that add the least recomputation per byte they free,
following the benefit-per-size principle similar to Least Hit Density (LHD)~\cite{lhd} and scores a candidate eviction set $E$ as
\setlength{\abovedisplayskip}{4pt}\setlength{\belowdisplayskip}{4pt}%
\begin{equation}
  \raisebox{2.5pt}{$\displaystyle\mathrm{score}(E)=\frac{\text{\small frequency-weighted extra prefill time}}
                         {\text{\small GPU bytes freed locally}}.$}
  \label{eq:eviction-score}
\end{equation}
The numerator is the \textit{recomputation cost} of $E$. Deleting $E$ shifts each
affected request's distributed reuse boundary in $P$ earlier in the prefix; \sys{} converts the
extra tokens to replay into prefill time and weighs each request by how often its
prefix was reused among the most recent $N$ requests, since frequently reused
prefixes are more likely to be hit again. Tracking these requests needs only their
token ids.
Recomputation typically
dominates over transfer cost for long prefixes (\S\ref{ssec:large-scale-bandwidth},
Figure~\ref{fig:fetch-vs-recompute}); when scores are tied, cross-replica GPU fetching is chosen over host-memory loading. The denominator counts the physical bytes
reclaimed on the replica.

\sys{} evicts in two steps. It first deletes copies whose removal keeps every
boundary in $P$, such as state duplicated on another replica.
To prevent \textit{simultaneous deletion across multiple replicas}, only the replica that used a duplicated copy less recently treats it as free (obtained from the directory, staleness permitted), so the two replicas do not both delete it.
It then deletes the lowest-scoring sets until the replica's remaining
memory demand is met, updating only the scores that each deletion affects. On the
workloads in Figure~\ref{fig:workload-overview}, this policy is significantly better
\looseness=-1 than local recency- or frequency-based eviction and approaches the best offline policy
found.
The benefits come from both cross-replica state consideration and handling hybrid attention by tracking reuse boundary.%

\subsection{Deduplicating  weights across replicas}
\label{ssec:weight-fetching}

In \sys{},
we use asymmetric weights, differentiating between replicas with full weights,
and replicas with partial weights%
\looseness=-1 . The latter only store selected model layers, and rely on layer-wise weight fetching from other replicas. Replicas are \textit{heterogeneous} in both the number of layers and the layer indices they store.

\begin{figure}[t]
  \centering
\begin{tikzpicture}[x=1.04cm,y=0.85cm,
  every node/.style={font=\sffamily\fontsize{7}{8}\selectfont,inner sep=1pt},
  resident/.style={draw=black!65,fill=black!12,line width=0.5pt},
  absentB/.style={draw=black!45,fill=white,densely dotted,line width=0.7pt},
  fetched/.style={draw=CacheTransfer!85!black,fill=CacheTransfer!30,line width=0.6pt},
  missing/.style={draw=CacheTransfer!85!black,fill=white,densely dotted,line width=0.7pt},
  comp/.style={draw=CacheState!80!black,fill=CacheState!25,line width=0.4pt},
  compf/.style={comp},
  fetch/.style={draw=CacheTransfer!85!black,fill=CacheTransfer!15,line width=0.5pt},
  stall/.style={draw=CacheReplay!85!black,fill=CacheReplay!12,pattern=north east lines,pattern color=CacheReplay!80!black,line width=0.4pt}]
  \path[use as bounding box] (-1.45,0.50) rectangle (6.15,4.92);
  \begin{scope}[xshift=0.47cm]
  \node[anchor=east] at (-0.08,3.33) {Layers on A};
  \foreach \l in {0,...,11} {
    \pgfmathsetmacro{\xx}{\l*0.30}
    \ifnum\l=4 \draw[fetched] (\xx,3.20) rectangle ++(0.26,0.26);
    \else\ifnum\l=7 \draw[missing] (\xx,3.20) rectangle ++(0.26,0.26);
    \else\ifnum\l=11 \draw[missing] (\xx,3.20) rectangle ++(0.26,0.26);
    \else \draw[resident] (\xx,3.20) rectangle ++(0.26,0.26); \fi\fi\fi
  }
  \node[anchor=west] at (3.62,3.33) {$r=3/4$};
  \end{scope}
  \draw[resident] (-1.40,4.64) rectangle ++(0.22,0.20); \node[anchor=west] at (-1.13,4.74) {Permanent};
  \draw[fetched] (0.12,4.64) rectangle ++(0.22,0.20); \node[anchor=west] at (0.39,4.74) {Fetched};
  \draw[missing] (1.40,4.64) rectangle ++(0.22,0.20); \node[anchor=west] at (1.67,4.74) {Not resident};
  \draw[comp] (3.05,4.64) rectangle ++(0.22,0.20); \node[anchor=west] at (3.32,4.74) {Compute 1 layer};
  \draw[stall] (5.22,4.64) rectangle ++(0.22,0.20); \node[anchor=west] at (5.49,4.74) {Stall};
  \begin{scope}[xshift=0.47cm]
  \node[anchor=east] at (-0.08,4.25) {Layers on B};
  \foreach \l in {0,...,11} {
    \pgfmathsetmacro{\xx}{\l*0.30}
    \ifnum\l=3 \draw[missing] (\xx,4.12) rectangle ++(0.26,0.26);
    \else\ifnum\l=6 \draw[missing] (\xx,4.12) rectangle ++(0.26,0.26);
    \else\ifnum\l=10 \draw[missing] (\xx,4.12) rectangle ++(0.26,0.26);
    \else \draw[resident] (\xx,4.12) rectangle ++(0.26,0.26); \fi\fi\fi
  }
  \node[anchor=west] at (3.62,4.25) {$r=3/4$};
  \foreach \l in {4,7,11} {
    \pgfmathsetmacro{\xx}{\l*0.30+0.13}
    \draw[-{Stealth[length=4pt,width=4pt]},CacheTransfer!85!black,line width=0.9pt] (\xx,4.10) -- (\xx,3.50);
  }
  \foreach \l in {3,6,10} {
    \pgfmathsetmacro{\xx}{\l*0.30+0.13}
    \draw[-{Stealth[length=4pt,width=4pt]},black!35,line width=0.9pt] (\xx,3.48) -- (\xx,4.08);
  }
  \node[anchor=west,align=left,text=CacheTransfer!80!black,font=\sffamily\fontsize{7}{7.5}\selectfont] at (3.62,3.80) {B $\to$ A: fetch\\layers 4, 7, 11};
  \end{scope}
  \draw[black,densely dotted,line width=0.5pt] (-1.40,3.07) -- (6.10,3.07);
  \node[anchor=east] at (-0.08,2.77) {Long prefill}; \node[anchor=east] at (-0.08,2.35) {Fetch};
  \foreach \l in {0,...,11} {
    \pgfmathsetmacro{\xs}{0.5*\l}
    \ifnum\l=4 \def\st{compf}\else\ifnum\l=7 \def\st{compf}\else\ifnum\l=11 \def\st{compf}\else\def\st{comp}\fi\fi\fi
    \draw[\st] (\xs,2.62) rectangle ++(0.5,0.30);
  }
  \draw[fetch] (0,2.22) rectangle (1,2.48);   \node at (0.5,2.35) {fetch 4};
  \draw[fetch] (1,2.22) rectangle (2,2.48);   \node at (1.5,2.35) {fetch 7};
  \draw[fetch] (2.5,2.22) rectangle (3.5,2.48); \node at (3.0,2.35) {fetch 11};
  \node[anchor=west] at (6.02,2.55) {};
  \node[anchor=west,text=CacheTransfer!80!black] at (3.62,2.35) {fetches hidden};
  \begin{scope}[yshift=-0.10cm]
  \node[anchor=east] at (-0.08,1.67) {Short tail}; \node[anchor=east] at (-0.08,1.25) {Fetch};
  \foreach \s/\l in {0/0,0.1/1,0.2/2,0.3/3,1.0/4,1.1/5,1.2/6,2.0/7,2.1/8,2.2/9,2.3/10,3.0/11} {
    \ifnum\l=4 \def\st{compf}\else\ifnum\l=7 \def\st{compf}\else\ifnum\l=11 \def\st{compf}\else\def\st{comp}\fi\fi\fi
    \draw[\st] (\s,1.52) rectangle ++(0.1,0.30);
  }
  \draw[stall] (0.4,1.52) rectangle (1.0,1.82);
  \draw[stall] (1.3,1.52) rectangle (2.0,1.82);
  \draw[stall] (2.4,1.52) rectangle (3.0,1.82);
  \node[anchor=south,text=CacheReplay!85!black] at (1.65,1.84) {stalls};
  \draw[fetch] (0,1.12) rectangle (1,1.38);   \node at (0.5,1.25) {fetch 4};
  \draw[fetch] (1,1.12) rectangle (2,1.38);   \node at (1.5,1.25) {fetch 7};
  \draw[fetch] (2,1.12) rectangle (3,1.38);   \node at (2.5,1.25) {fetch 11};
  \draw[-{Stealth[length=4pt,width=4pt]},CacheKV!85!black,line width=0.9pt] (3.25,1.67) -- (4.05,1.67);
  \node[anchor=south,text=CacheKV!85!black] at (3.45,1.86) {\# tokens $<\tau$};
  \node[draw=CacheKV!85!black,fill=CacheKV!8,text=CacheKV!85!black,line width=0.6pt,rounded corners=1pt,align=center,inner sep=2pt,anchor=west]
    at (4.1,1.67) {replica with $r=1$};
  \draw[black,-{Stealth[length=3pt]},line width=0.5pt] (0,0.92) -- (6.1,0.92);
  \node[anchor=south east] at (6.1,0.96) {time};
  \end{scope}
\end{tikzpicture}

  \caption{\textbf{Weight fetching with residency factor $r$ and tail threshold $\tau$.}
  Replicas A and B each keep $3/4$ of the layers; A fetches layers 4, 7 and 11 from B. Each orange block is A computing one layer of a request's uncached tokens. A long prefill hides each fetch behind computation; a short tail (e.g. short prompt, few uncached tokens) stalls, so the router sends tails under $\tau$ tokens to a replica with $r=1$.}%
  \label{fig:partial-weight-residency}
\end{figure}
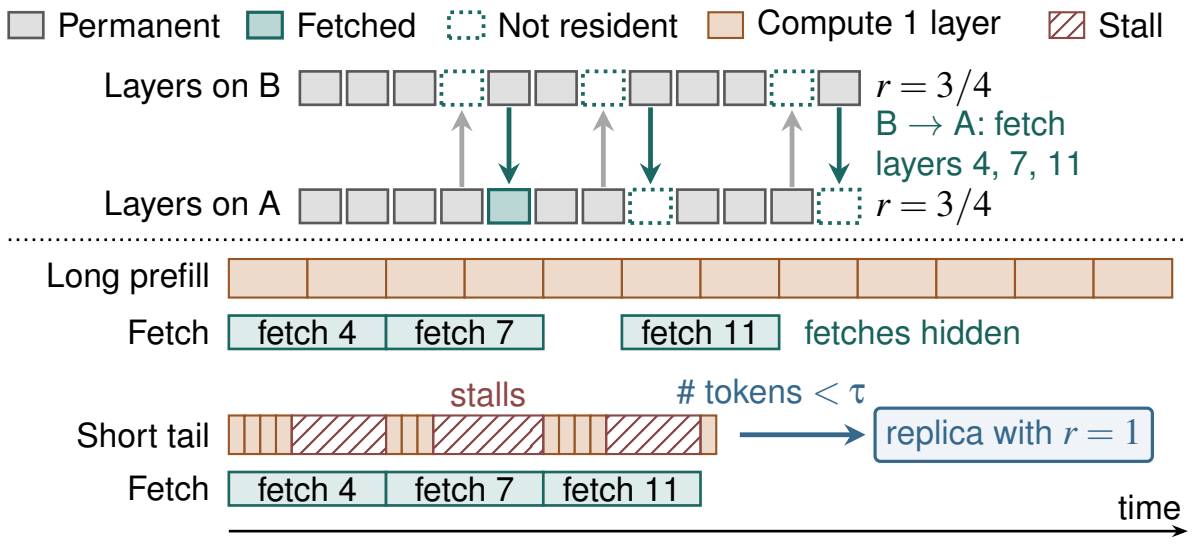

\paragraph{Weight fetching can stall model execution.}
Storing only partial weights frees GPU memory for caching and runtime states, but weight fetching can then stall model execution.
Simply put, \sys{} experiences a weight stall if the computation time is shorter than the communication time.
Figure~\ref{fig:partial-weight-residency} shows that a short tail can stall on fetches that a long prefill hides.
Weight-fetching stalls have appeared in host memory offloading settings.
For example, vLLM's CPU weight offloader, ZeRO-Inference and FlexGen prefetch upcoming layers
and wait for each layer's weight copy before executing
it~\cite{vllm-weight-prefetch, zero-inference,flexgen}.
\looseness=-1 DWDP~\cite{li2026dwdp} also fetches MoE experts from peer GPUs over NVLink, but to avoid expert-parallel synchronization within a single DP replica. While offloading-based approaches mostly target resource-constrained scenarios, \sys{} mainly fetches weights among \textit{multiple replicas} to have more space for caching.%

This creates a feedback loop:
fetching more layers leaves fewer resident weights and more GPU memory for cache;
more cache raises the hit ratio; higher hit ratios leave fewer uncached tokens to
compute; and less computation hides less of each fetch, so weight stalls grow.
This feedback loop warrants two new optimizations in \sys{} that are critical for performance: deciding the weight residency factor ($r$) and the token routing threshold ($\tau$), which we describe next.

\paragraph{Selecting the weight residency factor ($r$).}
\sys{} picks the residency factor that saves the most prefill time. While offloading-based systems often decide how many layers to keep on the GPU based on whether the model can fit or not~\cite{zero-inference,flexgen}, \sys{}  weighs the reuse that the freed memory brings against the stalls that weight fetching leads to:
\begin{multline}
      \mathrm{saving}(r)=\text{\small prefill time saved by a larger cache} \;-\; \\
        \text{\small prefill time spent stalling for weights}.
\end{multline}
The first term is the benefit of fetching more layers. \sys{} estimates it from the prefix cache's \emph{miss-ratio curve} (MRC) constructed offline~\cite{mattson-mrc, shards}: the fraction of prompt tokens that miss in the cache, and so must be recomputed, as a function of cache capacity.
A candidate $r$ frees the memory of the layers it fetches and adds it to the cache; reading the curve at the current and the enlarged cache capacity gives the tokens that become cache hits instead of being recomputed.
The second term is the cost of fetching more layers.
\sys{} measures the time to fetch a layer and the time to compute a layer, which depends on the context tokens per request.

Given $r$, \sys{} keeps the first few layers resident and spreads the fetched layers evenly over the rest, so every fetch has the computation of the resident layers before it to overlap with.
When several replicas hold partial weights, \sys{} allocates each replica an alternating set of missing layers.

\paragraph{Routing prefix tails to full-weight replicas (e.g. decode) under a token threshold ($\tau$).}

When a prefix hit or the final prefill chunk leaves only a short span of uncached tokens, little computation remains to hide weight fetches (\S\ref{ssec:sensitivity})%
.

\sys{} uses an adaptive policy: the router sends a tail (e.g. number of tokens < $\tau$) to a full-weight decode replica when computing it on a partial replica would take less time than fetching that replica's missing layers.
The decode replica computes the tail without fetching weights and continues decoding the request; spans with more uncached tokens are still processed on prefill replicas with partial weights.
While partial or conditional disaggregation similarly runs some prefills on the decode worker~\cite{dynamo-conditional-disagg,ppd-disagg,kairos-deflection,taichi,libra},
typically when the uncached prompt is short or the prefill workers are loaded, \sys{} differs in why it routes: it adaptively routes a tail when a partial replica's weight fetches would stall that tail's computation. We evaluate this tradeoff in \S\ref{ssec:sensitivity}.%

\section{Implementation}
\label{sec:peer-prefix-implementation}
\label{sec:implementation}

\looseness=-1
We implemented \sys{} from scratch in 69.9k lines of C++20/CUDA and 4.2k lines of Python, excluding comments, tests and third-party code\footnote{Generative-AI coding assistants helped modify code and analyze outputs; the authors verified everything and take responsibility.}. It consists of a model executor (30.6k lines), a scheduler and cache manager (13.9k), a state-transfer engine
for KV and weights (12.4k; \S\ref{sec:design-retention}, \S\ref{ssec:weight-fetching}), an OpenAI-compatible router (7.7k), and the replica-aware eviction policy (2.8k; \S\ref{ssec:replica-aware-eviction-policy}).%

\paragraph{%
Supporting host-memory KV cache offloading.}%
While \sys{}'s main contribution lies in rack-scale memory pooling, it also supports host-memory offloading. Each GPU allocates a host pool on its Grace NUMA node.
\sys{} moves attention-KV page or recurrent-state checkpoint between host and GPU memory via copy-engine stream, without using SMs.
Distributed reuse boundary counts host copies: a prefix whose page or checkpoint is in the replica's host pool stays reusable.%

\paragraph{Making eviction scoring efficient.}%
\label{sec:impl-eviction-scoring}
\sys{} avoids rescoring every cached copy (Equation~\ref{eq:eviction-score}) after an eviction.
It keeps a bounded history of request arrivals responsible for the cached content, weighted by their arrival count.
A reverse index maps each such page or
checkpoint to the recorded prompts whose reusable prefix could change when
that copy is deleted. \looseness=-1 After an eviction, \sys{} revisits only those prompts
and updates the scores of affected candidates.

\paragraph{Cache metadata directory.}%
\looseness=-1 Each directory entry is a fixed-size record (80 bytes) describing one page of cached state, whereas the page it describes holds hundreds of kilobytes per GPU.
The directory therefore costs a negligible fraction of the state it tracks: even with tens of thousands of peer entries, each replica's directory stays within a few megabytes.%

Supp.~\S\ref{sec:appendix-impl} details the transfer threads, fault tolerance, weight buffers, CUDA graphs and static memory pools.%

\Needspace{4\baselineskip}
\section{Evaluation}
\label{sec:evaluation}
\label{sec:eval-questions}

Our evaluation aims to answer the following questions:

\begin{itemize}
    \item How does \sys{} compare with systems with host-memory offloading?
    (\S\ref{ssec:comparison-with-baselines-on-host-memory})
    \item How does host memory size affect \sys{}'s relative performance to baseline systems? (\S\ref{ssec:host-memory-impact-on-perf})
    \item Does deadline-aware chunking reduce tail latency? (\S\ref{ssec:scale-up-domain-comm-management})
    \item How sensitive is \sys{}'s performance to the weight residency factor $r$ and the  tail routing threshold $\tau$? (\S\ref{ssec:sensitivity})
    \item How does \sys{} compare with alternative deployments such as Wide-EP or pipeline parallelism (PP)? (\S\ref{ssec:other-deployment})
\end{itemize}

\newcommand{\EvalScoringFigure}{%
\begin{figure}[t]
\centering
\captionsetup[subfigure]{skip=0pt}
\begin{subfigure}[b]{.575\columnwidth}
  \centering
  \includegraphics[height=1.3in]{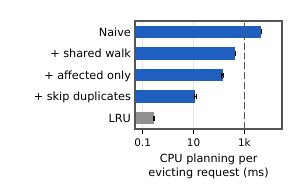}
  \caption{CPU planning time}\label{fig:eval-scoring-cpu}
\end{subfigure}\hfill
\begin{subfigure}[b]{.42\columnwidth}
  \centering
  \includegraphics[height=1.3in]{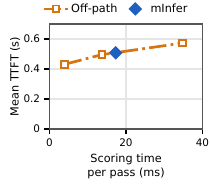}
  \caption{TTFT versus scoring time}\label{fig:eval-scoring-ttft}
\end{subfigure}
\caption{\textbf{CPU cost of eviction scoring.} (a) Optimizations
(\S\ref{sec:impl-eviction-scoring}) are cumulative;
Medians (p10--p90) of 20 replays of 64 SWE-smith reclamation batches.
Dashed line: mean GPU forward time per request in L-Eval serving, which
runs concurrently with scoring on a host thread
(Supp.~\S\ref{sec:eval-scoring-overhead}). (b) Mean TTFT versus scoring time.}%
\label{fig:eval-scoring-plan}
\end{figure}%
}

\subsection{Methodology}
\label{sec:eval-setup}

\paragraph{Workloads.%
}%
We evaluate with the following workloads (Request length distributions are in \figref{fig:workload-io-cdf} of Supp.~\S\ref{sec:appendix-eval}):%
\begin{itemize}
\item \textbf{NarrativeQA}~\cite{narrativeqa} represents long-document
question answering over books and movie scripts.
\item \textbf{Mooncake  trace}~\cite{mooncake,mooncake-traces} is a workload released with Mooncake.
Mooncake built it from ShareGPT~\cite{sharegpt-split} (multi-turn user conversations with ChatGPT), L-Eval~\cite{leval} (question answering and summarization over long documents) and LooGLE~\cite{loogle} (questions whose answers depend on information spread across long documents) in equal ratio.
\item
\textbf{Claude Code agent traces}~\cite{cc-traces-weka} are SemiAnalysis's traces of Claude Code agentic coding sessions.
We follow NVIDIA AIPerf's replay of these traces~\cite{cc-traces-weka}.
\item \looseness=-1 \textbf{SWE-bench Pro agent traces}~\cite{codex-swebenchpro-traces} are vLLM's traces of the Codex coding agent on SWE-bench Pro tasks~\cite{swe-bench-pro}.
\end{itemize}

\paragraph{Models (Table~\ref{tab:evaluation-models}).}
Our main comparison uses Kimi K3 (labeled ``Kimi'')~\cite{k3-config,kimi-linear}, DeepSeek-V3.2 (labeled ``DeepSeek'')~\cite{deepseek32-model},
Qwen3.8-2.4T-A95B (labeled ``Qwen'')%
~\cite{qwen38-nvfp4}, and GLM-5.3 (labeled ``GLM'')~\cite{glm53-model}.
\begin{table}[t]
\centering
\footnotesize
\caption{\textbf{Models used in the evaluation}.}
\label{tab:evaluation-models}
\begin{tabular*}{\columnwidth}{@{\extracolsep{\fill}}l@{\hspace{1pt}}r@{\hspace{4pt}}r@{\hspace{4pt}}r@{\hspace{4pt}}l@{}}
\toprule
Model & Params & \shortstack{Weight\\precision} & \shortstack{Checkpoint\\size (GB)} & Attention \\
\midrule
Kimi K3~\cite{k3-config} & 2.8T & MXFP4 & 1,561 & KDA+MLA \\
DeepSeek-V3.2~\cite{deepseek32-model} & 685B & FP8 & 689 & MLA+DSA \\
Qwen3.8-2.4T-A95B~\cite{qwen38-nvfp4} & 2.4T & NVFP4/BF16 & 1,447 & GDN+GQA \\
GLM-5.3~\cite{glm53-model} & 753B & FP8 & 756 & MLA+DSA \\
\bottomrule
\end{tabular*}
\end{table}

\begin{table}[t]
\centering
\footnotesize
\caption{\textbf{GPU testbeds used in the evaluation}.}
\label{tab:evaluation-testbeds}
\begin{tabular*}{\columnwidth}{@{\extracolsep{\fill}}l@{\hspace{3pt}}l@{\hspace{3pt}}r@{\hspace{3pt}}r@{\hspace{3pt}}r@{}}
\toprule
GPU & \shortstack{Scale-up\\system} & \shortstack{GPUs in\\domain} & HBM/GPU & \shortstack{GPU pair NVLink\\unidirectional (GB/s)} \\
\midrule
GB300~\cite{nvidia-gb300} & NVL72 & 72 & 288 GB & 900 \\
GB200~\cite{nvidia-gb200-nvl36} & NVL16 & 16 & 192 GB & 900 \\
B300~\cite{nvidia-hgx-ai-factory-components} & HGX B300 & up to 8 & 288 GB & 900 \\
\bottomrule
\end{tabular*}
\end{table}

\begin{figure*}[tp]
  \centering
  \includegraphics[width=.8\textwidth,trim=0 6.6bp 0 4.6bp,clip]{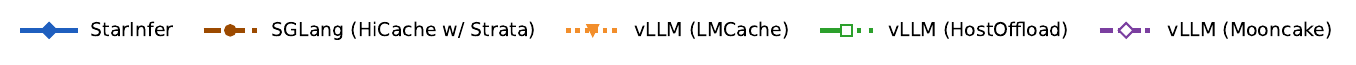}
  \par\vspace{1pt}
  \begin{tabular}{@{}c@{\hspace{5pt}}c@{\hspace{2pt}}c@{\hspace{2pt}}c@{\hspace{2pt}}c@{}}
    & \textbf{\scriptsize DeepSeek} & \textbf{\scriptsize GLM} & \textbf{\scriptsize Qwen} & \textbf{\scriptsize Kimi} \\[1pt]
    \noalign{\vskip -6pt}
    & {\tiny (3P1D, 16 GB200)} & {\tiny (3P1D, 16 GB200)} & {\tiny (2P1D, 24 GB300)} & {\tiny (2P1D, 24 GB300)} \\[1pt]
    \raisebox{4pt}{\rotatebox{90}{\shortstack{\textbf{\scriptsize NarrativeQA}\\{\tiny (ISL=59.6k, OSL=12)}}}} &
    \includegraphics[scale=0.44]{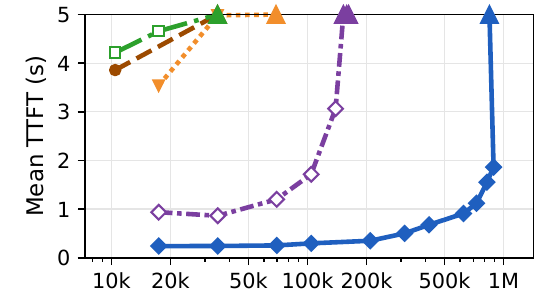} &
    \includegraphics[scale=0.44]{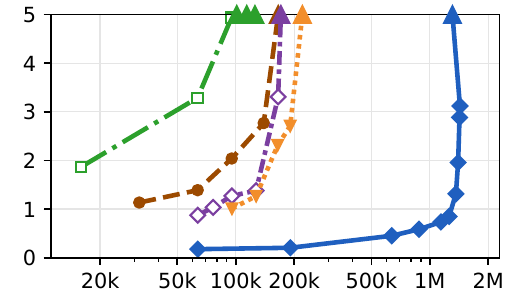} &
    \includegraphics[scale=0.44]{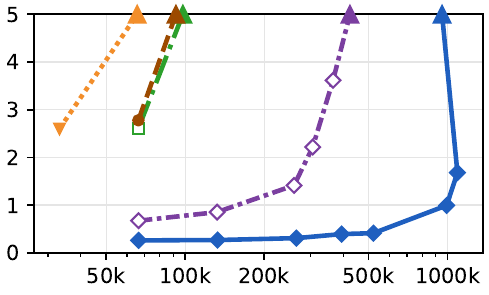} &
    \includegraphics[scale=0.44]{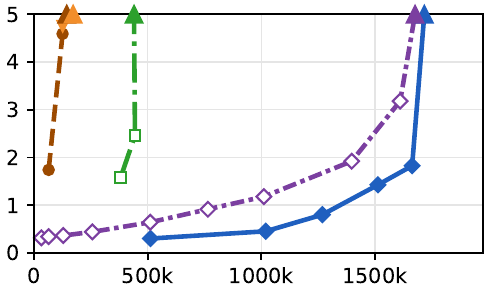} \\[1pt]
    \raisebox{4pt}{\rotatebox{90}{\shortstack{\textbf{\scriptsize Mooncake trace}\\{\tiny (ISL$\approx$13k, OSL$\approx$120)}}}} &
    \includegraphics[scale=0.44]{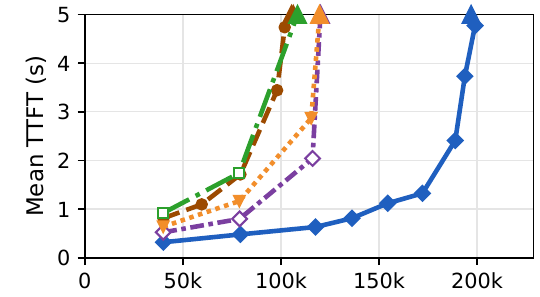} &
    \includegraphics[scale=0.44]{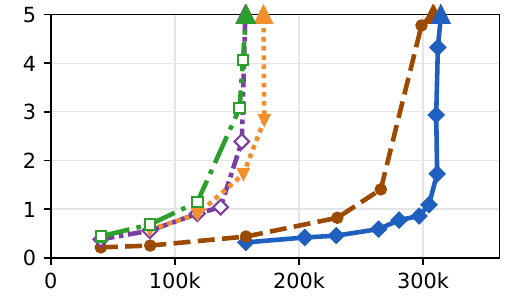} &
    \includegraphics[scale=0.44]{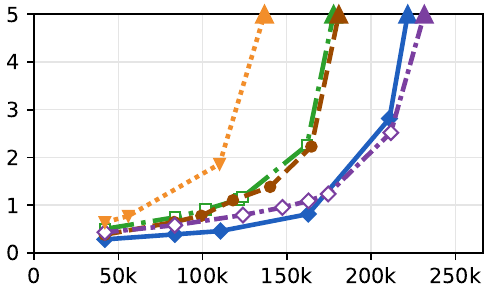} &
    \includegraphics[scale=0.44]{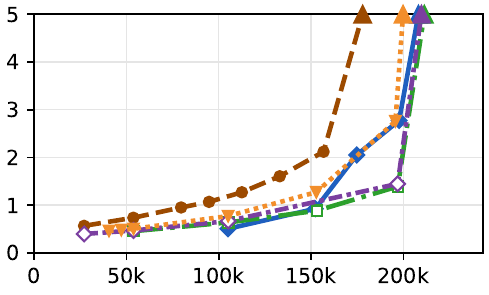} \\[1pt]
    \raisebox{4pt}{\rotatebox{90}{\shortstack{\textbf{\scriptsize Claude Code}\\{\tiny (ISL=53.5k, OSL=62)}}}} &
    \includegraphics[scale=0.44]{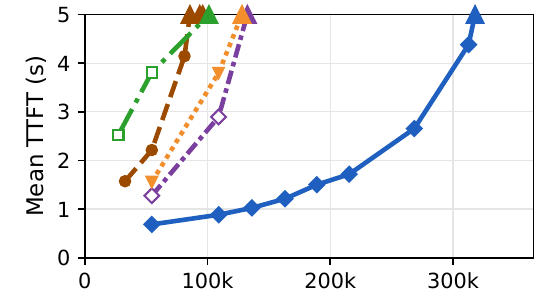} &
    \includegraphics[scale=0.44]{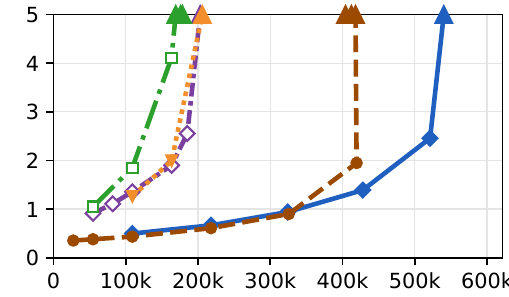} &
    \includegraphics[scale=0.44]{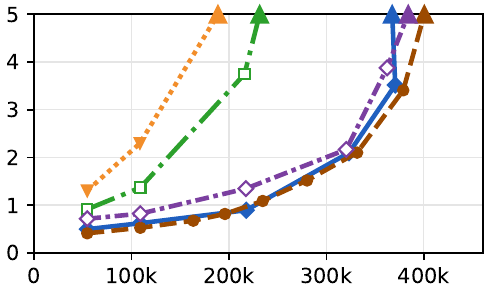} &
    \includegraphics[scale=0.44]{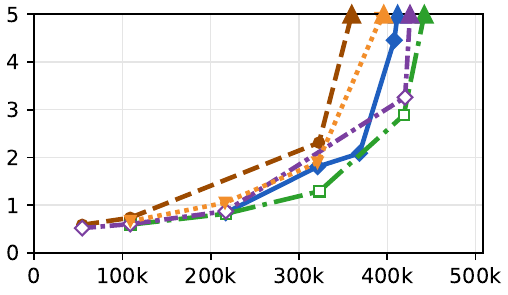} \\[1pt]
    \raisebox{4pt}{\rotatebox{90}{\shortstack{\textbf{\scriptsize SWE-bench Pro}\\{\tiny (ISL=62.4k, OSL=62)}}}} &
    \includegraphics[scale=0.44]{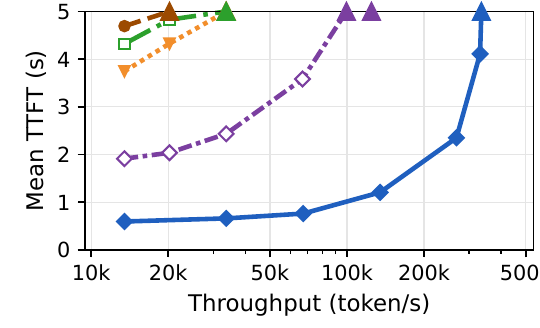} &
    \includegraphics[scale=0.44]{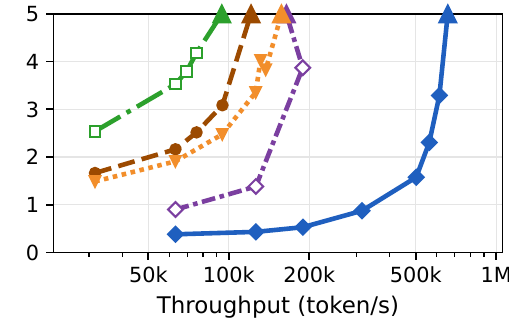} &
    \includegraphics[scale=0.44]{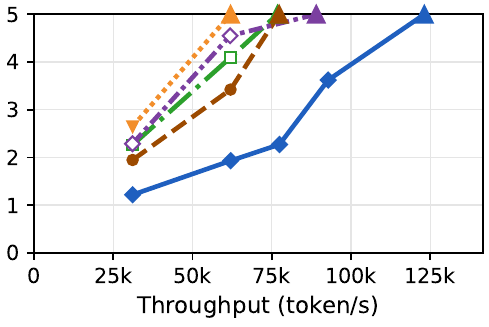} &
    \includegraphics[scale=0.44]{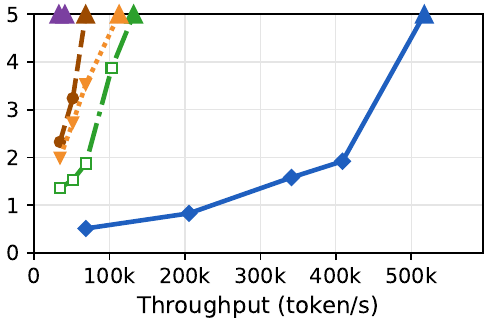}
  \end{tabular}
  \caption{\textbf{Macrobenchmark with 125\,GB host memory per  GPU~\cite{mooncake}.}
  Triangles ({\color[HTML]{777777}$\blacktriangle$}) mark the first point beyond the axis.%
  }
  \label{fig:request-latency-throughput-models}
  \label{fig:nvl16-macro}
\end{figure*}

\paragraph{Testbeds (Table~\ref{tab:evaluation-testbeds}).}
The macrobenchmark uses 16 GB200 (NVL16) and 24 GB300 (NVL72) GPUs.
The GB200 NVL16 domain is also used for microbenchmarks (\S\ref{sec:eval-micro}).
Due to testbed constraints, prefill-to-decode KV transfers cross trays over multi-node NVLink (MNNVL). We expect this to become common: scale-up domains keep growing (to 576, \S\ref{ssec:large-scale-bandwidth}), a prefill replica often spans eight GPUs~\cite{baseten-kimi-k3}, and decode can reach peak per-GPU throughput at 16 GPUs~\cite{pegainfer-glm52-ep} (\S\ref{ssec:other-deployment}), so one large domain can hold several prefill and decode replicas.%

\paragraph{Baselines.}
We compare with the following baselines:
\begin{itemize}
\item \textbf{vLLM (HostOffload)} runs vLLM (0.32.0) with its built-in offloading connector, which spills KV blocks and recurrent states to host memory
over NVLink-C2C~\cite{vllm-connector-api}, and moves KV from prefill to decode with NIXL over MNNVL~\cite{vllm-nixl-guide}.%
\item
\textbf{vLLM (Mooncake)}
runs vLLM with the MooncakeStoreConnector
sharing one Mooncake host pool~\cite{vllm-mooncake-store,mooncake}
as NVLink-shareable host memory~\cite{mooncake-pr-5225}.
\item
\textbf{vLLM (LMCache)}
runs vLLM with LMCache's multiprocess connector, which stores the recurrent state of hybrid models together with their attention KV~\cite{lmcache,lmcache-hybrid}. Each prefill replica uses one LMCache server per NUMA node.
\item
\textbf{SGLang (HiCache with Strata)}
runs SGLang (0.5.23)
HiCache with the GPU-assisted I/O kernels and page-first host layout that Strata introduced%
~\cite{strata,sglang-hicache-design}.
\end{itemize}
In
\S\ref{sec:eval-macro}, every system, including \sys{}, has 125~GB of host memory per prefill GPU (following Mooncake~\cite{mooncake}), and every system routes requests to prefill replicas with SGLang's cache-aware policy%
~\cite{sglang-router,sglang-router-v032}.
The rest of host memory is used for non-inference-related tasks, such as the engines' CPU processes, model checkpoint loading and pinned transfer buffers.
Supp.~\figref{fig:base-parity} compares \sys{} without its memory pooling designs introduced in this paper against vLLM and SGLang without offloading, with similar performance.%

\subsection{Macrobenchmarks}
\label{sec:eval-macro}
\label{sec:eval-end-to-end}

\label{ssec:offloading-macrobench}

\subsubsection{Comparison with baselines with host memory}
\label{ssec:comparison-with-baselines-on-host-memory}
\begin{figure*}[t]
  \centering
  \includegraphics[width=\textwidth]{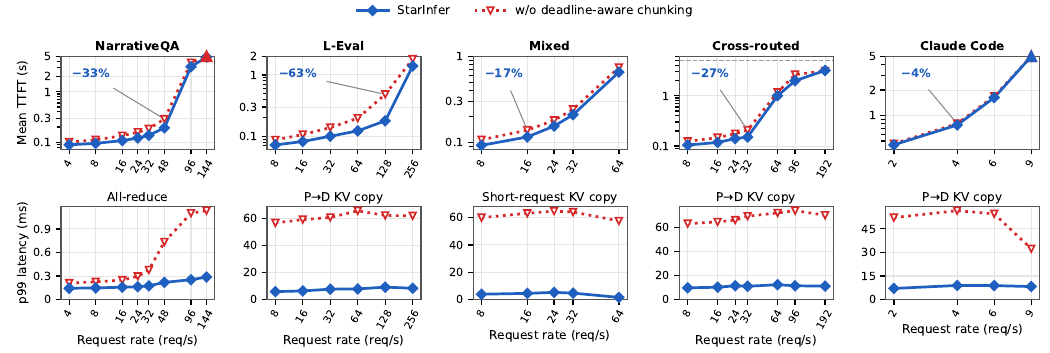}
  \caption{\textbf{Effect of deadline-aware chunking.}
  2P1D on GB200 (NVL16), DeepSeek-V3.2.
  Top row: mean TTFT (log scale);
  Bottom row: p99 latency of the transfer each workload stresses%
  .
  \emph{Mixed} and \emph{Cross-routed} are constructed from 60 cached NarrativeQA stories: Mixed replaces half of the requests with uncached 2k-token prompts%
  .%
  }
  \label{fig:comm-interference}\label{fig:comm-interference-swe}
\end{figure*}

\looseness=-1 Figure~\ref{fig:nvl16-macro} compares \sys{} with the baselines.
The benefit of \sys{} depends on two factors: the hit ratio each system achieves, and the memory tier (host, GPU, and in \sys{}, peer-GPU's memory) that serves its hits.
A higher hit ratio leaves less prefill, and a faster tier restores the reused part sooner (\S\ref{ssec:large-scale-bandwidth}); both raise the load at which
queueing starts.%

\looseness=-1 \textbf{Under memory pressure, \sys{} brings substantial gain by caching more.} When the working set exceeds the GPU and host memory of a replica, as in NarrativeQA and SWE-bench Pro, the baselines suffer from low hit ratios and consequently worse performance. On NarrativeQA, \sys{} keeps a 96--99\% prompt hit ratio
 on all four models%
 , versus 35--71\% for SGLang%
 .
 \sys{} uses
 GPU memory from other replicas connected via high-speed interconnects~(\S\ref{sec:design-retention}), and
 relies on layerwise weight prefetching~(\S\ref{ssec:weight-fetching}) to
 save more memory for caching.
 On GB200, \sys{} reaches 5.5--6.5$\times$ the best baseline's peak throughput on NarrativeQA (DeepSeek-V3.2, GLM-5.3) and $3.5\times$ on SWE-bench Pro (GLM-5.3); on GB300, about $2.5\times$ on NarrativeQA (Qwen3.8).%

\textbf{Under mild memory pressure, \sys{} serves more hits from GPU memory.} \looseness=-1 When the working set does not fit in GPU memory but fits in GPU and host memory together, as in the Mooncake trace and Claude Code traces, every system reaches a similar hit ratio (for example, 82--90\% on DeepSeek-V3.2 and GLM-5.3 for \sys{} and vLLM (Mooncake)).
The systems differ in where these hits are served. \sys{} serves 40--72\% of prompt tokens from its own or a peer replica's GPU memory, whereas each baseline serves at most 36\% from its own GPU memory and the remainder from host memory. Fetching from a peer GPU over NVLink is several times faster than copying from host memory (\figref{fig:fetch-vs-recompute}), so \sys{} restores cached prefixes faster. \sys{} also serves more prefix from \textit{local} GPU memory, as layerwise weight fetching is able to save more local HBM for caching%
~(\S\ref{ssec:weight-fetching}).
On DeepSeek-V3.2, this lets \sys{} sustain about $1.7\times$ the throughput of vLLM (Mooncake) on the Mooncake trace \textit{at the same hit ratio}. \sys{}'s gain thus grows with how far the working set exceeds a replica's own GPU and host memory.%

\subsubsection{The impact of host memory on performance}
\label{ssec:host-memory-impact-on-perf}

\begin{figure}[t]
  \centering
  \includegraphics[scale=.83,trim=8bp 7.5bp 8bp 5.5bp,clip]{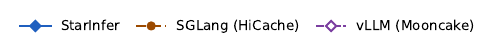}\par
  \begin{subfigure}[t]{0.49\columnwidth}
    \centering
    \includegraphics[width=\linewidth,trim=0 5bp 0 7bp,clip]{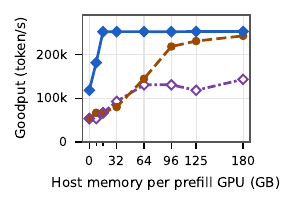}
    \caption{GLM-5.3, Mooncake trace}
    \label{fig:goodput-host-memory-glm-mooncake}
  \end{subfigure}\hfill
  \begin{subfigure}[t]{0.49\columnwidth}
    \centering
    \includegraphics[width=\linewidth,trim=0 5bp 0 7bp,clip]{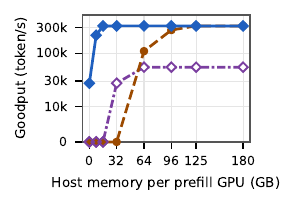}
    \caption{GLM-5.3, Claude Code trace}
    \label{fig:goodput-host-memory-glm-claude-code}
  \end{subfigure}
  \caption{\textbf{Goodput across host memory sizes.} Goodput is the
peak throughput with mean TTFT $\le$1~s. GLM-5.3, 16 GB200, 3P1D.%
  }
  \label{fig:goodput-host-memory}
\end{figure}

\looseness=-1 When the working set does fit into GPU memory for the baselines, \sys{} is comparable to baselines and offers little additional gain. Every system then serves its hits from local GPU memory, so pooling memory across replicas has little left to add. However, production working sets typically exceed GPU memory, and long-context and agentic KV caches outgrow even host memory%
~\cite{mooncake,nvidia-icms}.
Host memory therefore cannot be relied on to absorb the entire working set.
To study this regime, we select the workloads where \sys{} is close in performance to the baseline, and then we sweep the host memory per prefill GPU and report goodput, the highest throughput at which mean TTFT stays below 1~s (Figure~\ref{fig:goodput-host-memory}).

With little host memory, the baselines lose most of their hits, whereas \sys{} still retains reusable prefixes in the pooled GPU memory of all replicas~(\S\ref{sec:design-retention}).
\sys{}'s goodput only lowers when the host memory is significantly smaller,
whereas a baseline's goodput follows how much of the working set its host tier can hold.
On GLM-5.3, \sys{} reaches its peak goodput on the Claude Code traces with 8--16~GB of host memory, while SGLang sustains poor throughput until it has 64~GB, and needs about 96~GB to match \sys{}. vLLM (Mooncake)
similarly
keeps its goodput only down to 64~GB.%

\subsection{Microbenchmarks}
\label{sec:eval-micro}

\subsubsection{Deep dive into scale-up domain communication management}
\label{ssec:scale-up-domain-comm-management}

\figref{fig:comm-interference} compares \sys{} with and without deadline-aware chunking in a 2P1D deployment.
Deadline-aware chunking shortens the transfers a request waits for. Without it, every transfer is issued as soon as it is ready, so a KV transfer that becomes ready behind streamed weight layers waits for them.
On NarrativeQA, p99 all-reduce time
falls from 0.21--1.13\,ms to 0.14--0.30\,ms.
A weight transfer is held or chunked so that
a latency-sensitive all-reduce
never
shares the link with a large copy (\S\ref{sec:design-retention}). Chunking alone is not enough: with fixed 256\,MiB chunks, p99 all-reduce time is 2.3--4.1$\times$ higher and mean TTFT 9--12\% higher on NarrativeQA (Supp.~\figref{fig:chunking-only}) compared to with deadline awareness.%

The end-to-end TTFT improvement depends on the percentage of communication time in TTFT.
On NarrativeQA a request reuses a cached story and prefill computes only its question, so transfers dominate and mean TTFT drops by 11--33\% before the knee; raising the rate until TTFT passes 5\,s.
It drops by 11--17\% when half of the requests are short uncached prompts (Mixed), and by 15--27\% when the story is first fetched from the other prefill replica (Cross-routed), which stresses state fetching.
\looseness=-1 On Claude Code, prefill compute dominates and TTFT improves by 3--4\%, and both pass 5\,s at 9~req/s, although its prefill-to-decode transfers shorten significantly. Chunking costs little: TPOT is unchanged, and a forward waits for its streamed weights about as long as without chunking (\S\ref{ssec:weight-fetching}).%

\subsubsection{Sensitivity experiments}
\label{ssec:sensitivity}

\begin{figure}[t]
  \centering
  \captionsetup[subfigure]{skip=0pt}
  \includegraphics[scale=.83,trim=8bp 7.5bp 8bp 5.5bp,clip]{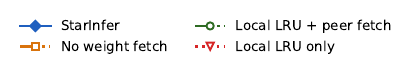}\par
  \begin{subfigure}[t]{.49\columnwidth}
    \centering
    \includegraphics[width=\linewidth]{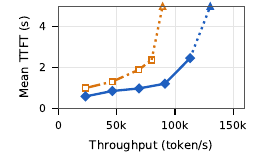}
    \caption{Cross-replica weight fetching}
    \label{fig:sensitivity-weight}
  \end{subfigure}\hfill
  \begin{subfigure}[t]{.49\columnwidth}
    \centering
    \includegraphics[width=\linewidth]{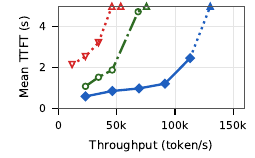}
    \caption{Eviction and cache fetching}
    \label{fig:sensitivity-cache}
  \end{subfigure}
  \includegraphics[scale=.83,trim=8bp 7.5bp 8bp 5.5bp,clip]{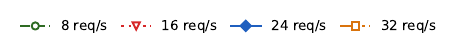}\par
  \begin{subfigure}[t]{.49\columnwidth}
    \centering
    \includegraphics[width=\linewidth]{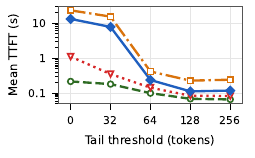}
    \caption{Tail routing threshold $\tau$, TTFT}
    \label{fig:sensitivity-tail-ttft}
  \end{subfigure}\hfill
  \begin{subfigure}[t]{.49\columnwidth}
    \centering
    \includegraphics[width=\linewidth]{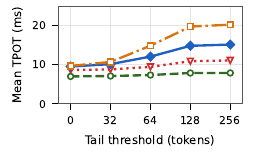}
    \caption{Tail routing threshold $\tau$, TPOT}
    \label{fig:sensitivity-tail-tpot}
  \end{subfigure}
  \includegraphics[scale=.83,trim=8bp 7.5bp 8bp 5.5bp,clip]{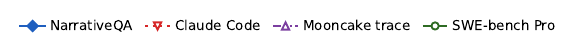}\par
  \begin{subfigure}[t]{.49\columnwidth}
    \centering
    \includegraphics[width=\linewidth]{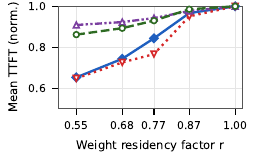}
    \caption{Residency factor $r$, TTFT}
    \label{fig:sensitivity-residency-goodput}
  \end{subfigure}\hfill
  \begin{subfigure}[t]{.49\columnwidth}
    \centering
    \includegraphics[width=\linewidth]{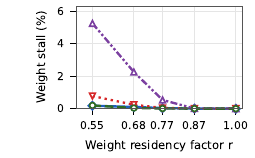}
    \caption{Residency factor $r$, weight stall}
    \label{fig:sensitivity-residency-stall}
  \end{subfigure}
  \caption{\textbf{Ablation experiments.} 2P1D on GB200 over DeepSeek-V3.2.
  (a) and (b): mean TTFT versus  token
  throughput on NarrativeQA.
  (c) and (d): mean TTFT (log scale) and mean TPOT on L-Eval%
.
  (e) and (f): mean TTFT
  (normalized to $r = 1$)
  and weight stall (share of prefill time
  waiting for streamed weights) on NarrativeQA and SWE-bench Pro at 1~req/s, and Claude Code and Mooncake trace at 2~req/s%
.}%
  \label{fig:sensitivity}
\end{figure}

\paragraph{Cross-replica weight fetching.}

\looseness=-1 Fetching
from the peer prefill replica frees memory for KV cache, raising the hit ratio from 43\% to 61\% and lowering TTFT, increasingly so at higher load (\figref{fig:sensitivity}\subref{fig:sensitivity-weight}).
Without it, every layer stays resident on every replica and the smaller cache misses more often, so prefill saturates at about two thirds of the load (2 versus 3~req/s). Decode is unaffected (TPOT within 0.1~ms), since the decode replica keeps all weights resident (\S\ref{ssec:weight-fetching}).%

\paragraph{Replica-aware eviction.}

Replacing \sys{}'s eviction policy (\S\ref{ssec:replica-aware-eviction-policy}) with local LRU, while keeping cross-replica fetching,
doubles TTFT at 1~req/s and halves the load at which the system saturates
(\figref{fig:sensitivity-cache}).
\looseness=-1
Without cross-replica fetching, a request reuses only the prefix cached on its own replica%
, as in existing engines~(\S\ref{sec:replica-local-cache})%
, so
the hit ratio halves
(61\% to 31--35\%), and TTFT at 1~req/s is $6\times$ \sys{}'s.%

\paragraph{Sensitivity to weight residency factor ($r$) and tail routing threshold ($\tau$).}

\looseness=-1 We vary how many layers each prefill replica keeps%
.
Lowering the residency factor $r$ frees more memory for KV cache, so the hit ratio rises and TTFT falls monotonically%
, while weight stalls remain small (\S\ref{ssec:weight-fetching};
\figref{fig:sensitivity}\subref{fig:sensitivity-residency-goodput},\subref{fig:sensitivity-residency-stall})%
.
We evaluate routing short tails to the full-weight replica (%
\figref{fig:sensitivity}\subref{fig:sensitivity-tail-ttft},\subref{fig:sensitivity-tail-tpot}%
)%
.
A request whose uncached tail has at most $\tau$ tokens skips the prefill replica
(\S\ref{ssec:weight-fetching}). On L-Eval, where about half of the requests qualify at $\tau{=}64$, mean TTFT at 24~req/s is 0.24~s, against 13~s when every request passes through a prefill replica ($\tau{=}0$). The cost is decode latency, because the decode replica computes these tails alongside its decode steps: TPOT rises from 9.6~ms to 12.1~ms at $\tau{=}64$ and to 15.2~ms at $\tau{=}256$.

Supp.~\S\ref{sec:appendix-eval} evaluates replica scaling, eviction-scoring cost and revocation.%

\subsubsection{Comparison with alternative deployments}
\label{ssec:other-deployment}

\begin{figure}[t]
  \centering
  \captionsetup[subfigure]{skip=0pt}
  \includegraphics[width=\columnwidth,trim=0 6bp 0 5bp,clip]{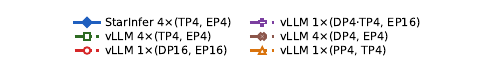}\par
  \begin{subfigure}[t]{.49\columnwidth}
    \centering
    \includegraphics[width=\linewidth]{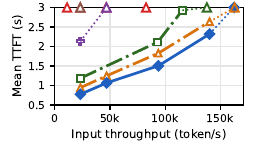}
    \caption{Prefill}%
    \label{fig:wide-ep-prefill}
  \end{subfigure}\hfill%
  \begin{subfigure}[t]{.49\columnwidth}
    \centering
    \includegraphics[width=\linewidth]{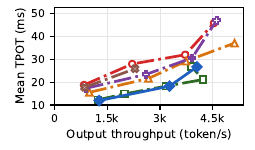}
    \caption{Decode}
    \label{fig:wide-ep-decode}
  \end{subfigure}\par\smallskip
  \begin{subfigure}[t]{.49\columnwidth}
    \centering
    \includegraphics[width=\linewidth]{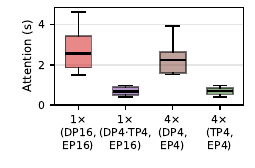}
    \caption{Attention compute per request}
    \label{fig:wide-ep-attn}
  \end{subfigure}\hfill%
  \begin{subfigure}[t]{.49\columnwidth}
    \centering
    \includegraphics[width=\linewidth]{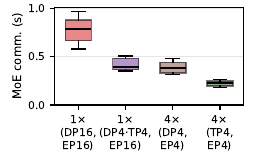}
    \caption{MoE communication per request}
    \label{fig:wide-ep-comm}
  \end{subfigure}
  \caption{\textbf{Comparison with Wide-EP and PP}. Qwen3-235B
  on NarrativeQA,
  16 GB200 GPUs. Labels show engines $\times$ (attention parallelism, MoE parallelism). (a) Mean TTFT versus input throughput.
  (b) Mean TPOT versus output throughput.
  (c, d) GPU kernel time per request
  (%
  torch profiler)%
  , one rank per DP group: (c) attention kernels; (d)
  MoE EP communication.%
  }
  \label{fig:wide-ep}
\end{figure}

This subsection addresses whether alternative deployments (Wide-EP and PP) still require multi-replica deployment in a rack and can benefit from rack-scale memory pooling. Wide-EP
mainly targets decode~\cite{sglang-large-scale-ep,deepinfer-deployment}. Because decode is memory-bound, spreading the experts over more GPUs reduces the expert weights that each GPU reads per step. Prefill is compute-bound, and a wider EP group mainly adds cross-GPU communication.
\looseness=-1 DeepSeek
thus serves prefill with EP and DP degrees
$\le$8~\cite{deepinfer-deployment}.

The results
in \figref{fig:wide-ep}
confirm the observation.
Attention per request is 3.5--4$\times$ longer at TP1 (1$\times$(DP16, EP16) and 4$\times$(DP4, EP4)) than at TP4, and spreading experts over 16 GPUs roughly doubles the MoE token exchange relative to keeping them within one tray. Similarly, a GLM-5.2 study on a GB300 NVL72 rack reports peak per-GPU decode throughput at EP16; at EP64, the per-layer all-to-all exceeds the expert GEMM time~\cite{pegainfer-glm52-ep}.
For prefill, \sys{} has the lowest TTFT, below
vLLM's best configuration (1$\times$(PP4, TP4)): it keeps TP4 attention within each tray and, by pooling its replicas' caches~(\S\ref{sec:design-retention})%
, reuses nearly twice the prefix tokens of
vLLM replicas (80--85\% versus 41--47\%). Given the above, and that scale-up domains are expanding (to 576 GPUs), we believe multi-replica deployment will be the norm and \sys{}'s designs can apply to these various deployment modes.
\looseness=-1

\section{Related Work}
\label{sec:related-work}

\paragraph{Memory pooling.}
\looseness=-1 \sys{} draws inspiration from traditional memory pooling. Similar to these works, each replica has fast access to local memory (GPU HBM instead of host memory) and can also fetch remote memory over a relatively slower interconnect (NVLink instead of RDMA or CXL). However, rack-scale memory pooling in \sys{} is fundamentally different from these works~\cite{legoos,aifm,carbink,pond,spirit}
(Supp.~\S\ref{sec:appendix-related}).

\paragraph{Distributed caching in LLM serving.}
\looseness=-1 Both Mooncake~\cite{mooncake} and LMCache provide a distributed cache backend on host memory~\cite{lmcache-mp,lmcache-p2p}; their hybrid support distinguishes
KV and recurrent groups~\cite{lmcache-hybrid}. PrfaaS~\cite{prfaas}
already describes a distributed hybrid prefix pool and global cache
management (\S3.2).
\looseness=-1 These systems pool host memory and storage behind the GPU and manage each replica's GPU cache locally; \sys{} instead pools GPU memory across replicas and makes eviction replica-aware.
Mooncake Store's object groups provide best-effort joint eviction and
shared lifetimes~\cite{mooncake-store-design}.
\looseness=-1
Grouping keeps related objects together but ignores whether a copy on another replica preserves a prefix's reuse, which \sys{}'s reuse boundary captures (\S\ref{ssec:replica-aware-eviction-policy}).%

\section{Conclusion}
\looseness=-1 Scale-up domains now host several
replicas of even the largest models, yet existing inference engines still
manage GPU memory for each replica independently: each replica stores its own copy of
the model weights and cached states and evicts based only on its own memory
pressure.
This paper argues that inference engines in large scale-up domains should
\textit{pool GPU memory at rack-scale} and deduplicate states (KV cache, model weights) across replicas, using scale-up
bandwidth to compensate for limited HBM capacity.
\sys{}
reaches up to $6.5\times$ the peak throughput of the best host-memory baseline on long-document question answering and up to $3.5\times$ on agentic coding traces.
\label{sec:main-end}

\section*{Acknowledgments}
Sky Computing Lab is supported by gifts from Accenture, Algorithmic SuperIntelligence Labs, Amazon, AMD, Anyscale, Broadcom, cmpnd, Google, IBM, Intel, Intesa Sanpaolo, Lambda, Lightspeed, Mirendil, NVIDIA, Soma Labs, and VESSL. 
Yang Zhou is supported by NSF Grant 2552193 and an Amazon Research Award.
Jiaxiang is supported by Singapore National Science Scholarship and NUS Development Grant.
We thank Yihan Zhang, Shawn Wei Chew for helpful discussion. We also would like to thank Verda and Mibura for testbed support. 

\FloatBarrier
\nocite{aibrix-production,aifm,amd-helios,anyscale-wide-ep-fault,asymcache,baseten-kimi-k3,carbink,cc-traces-weka,cla,codex-swebenchpro-traces,coreweave-kimi-k3,cuda-async-execution,deepinfer-deployment,deepseek-serving,deepseek-v2,deepseek32-model,deepseek32-paper,deepseek4-cache-layers,deepseek4-model,deepseek4-paper,distserve,dynamo-conditional-disagg,eep-fault,feplb,flexgen,glm53-model,gptoss-model,gpusync,he2025copier,infinite-llm,jenga,k3-config,kairos-deflection,kimi-linear,least-loaded-ep,legoos,leval,lhd,li2026dwdp,libra,llumnix,lmcache,lmcache-agent-trace,lmcache-hybrid,lmcache-mp,lmcache-p2p,lmdeploy-checkpoint-eviction,locomo,longmemeval,loogle,marconi,mattson-mrc,memserve,mooncake,mooncake-pr-5225,mooncake-resharding-rfc,mooncake-store-design,mooncake-traces,narrativeqa,nsa,nvidia-dgx-h100-h200-specs,nvidia-gb200-nvl36,nvidia-gb300,nvidia-grace-blackwell-interconnect,nvidia-grace-c2c-ports,nvidia-hgx-ai-factory-components,nvidia-hopper-tma,nvidia-icms,nvidia-nccl-copy-engines,nvidia-nvshmem,nvidia-vera-rubin-pod,nvidia-wide-ep,pegainfer-glm52-ep,pie,pond,ppd-disagg,preble,prfaas,qasper,quack-all-gather-gemm,qwen35-hf-cache,qwen35-model,qwen38-nvfp4,sarathi-serve,scaleup-contention-hotnets26,scaleup-frontier-hotnets26,scbench,sglang,sglang-breakable-cudagraph,sglang-cache-controls,sglang-cache-defaults,sglang-hicache-design,sglang-large-scale-ep,sglang-radix-eviction,sglang-router,sglang-router-v032,sglang-scheduler,sglang-unified,sglang-unified-eviction,shards,sharegpt-split,sparse-prefix,strata,swe-bench-pro,swesmith-trajectories,swiftcache,taichi,tent,tilelink,tokenlake,trtllm-kv-eviction,trtllm-parallelism,uccl-tran,uep,vllm,vllm-connector-api,vllm-cudagraph-design,vllm-data-parallel,vllm-dsa,vllm-engine-loop,vllm-generalized-reuse,vllm-hisparse,vllm-mooncake-store,vllm-native-admission,vllm-nixl-guide,vllm-prefix-eviction,vllm-weight-prefetch,yoco,zero-inference}
\bibliographystyle{plain}
\bibliography{references}
\clearpage
\appendix
\twocolumn[\section*{Supplementary Materials}\vspace{.5em}]
\label{sec:appendix}
\suppressfloats[t]

\section{Additional implementation details}
\label{sec:appendix-impl}
\paragraph{Fault tolerance over scale-up domain.}
\sys{} can back up a shard of weights
in host memory from the full-residency decode replica. A host-only backup (e.g. a shard of the TP8) colocated with a partial-weight replica can become the decoder in the time of failure in other GPUs. During normal operation, that group retains its usual partial-weight allocation. After failure, it frees sufficient cache space and loads the missing weights from host memory; those become active serving weights.

\paragraph{%
Rotating buffers for fetched weights.}%
A partial replica stores fetched layers in two reusable buffers rather than permanent memory, each sized for the largest fetched layer (4.1~GB per GPU in total for K3).
A copy CUDA stream fills the buffers in layer order from another replica: while computation uses the layer in one buffer, the next fetched layer is copied into the other.
Computation waits on an event recorded after each copy, and a buffer is overwritten with a new layer only after the computation kernels using its previous layer finish.%

\paragraph{%
Keeping transfers off the inference path.}
\sys{} separates transfer work from inference in two ways.
Each replica's master scheduler thread performs eviction, while a
\emph{shadow thread} exchanges messages and tracks transfer completion.
The shadow thread submits memory pinning requests;
copying starts after the masters acknowledge destination reservations
and source pins.

\paragraph{Issuing copies from helper processes.}
Each GPU issues KV and weight copies from helper processes with their own CUDA contexts. Within one process, copy-engine \texttt{cudaMemcpyAsync} calls can collide with the inference thread's \texttt{cudaGraphLaunch}, delaying computation. \sys{} builds the engine in C++ rather than Python, which simplifies coordination among the scheduler, shadow and copy threads.%

\paragraph{%
Full-forward CUDA graphs.}%
\sys{} captures complete prefill and decode forwards as CUDA graphs, including attention, MoE and collectives, and reuses a prefill graph across steps with the same padded token and KV capacities and sequence count. The piecewise prefill graphs of vLLM and SGLang can leave attention eager at graph boundaries~\cite{vllm-cudagraph-design,sglang-breakable-cudagraph}.%

\paragraph{%
Static GPU memory pool.}%
\sys{} allocates one GPU memory pool at start-up for running requests' KV, retained cached state and incoming copies. Attention KV and recurrent checkpoints are both paged, so either can be spilled to host memory. A source pin adds a reference to cached pages without duplicating them, and allocation generations detect stale page descriptors after a page is freed and reused.%

\paragraph{%
Host-memory pool.}%
On GB300, \texttt{cudaHostAlloc} memory is not long-term pinned: the kernel may migrate its pages (e.g. for NUMA balancing), and GPU writes into a migrating page fall from about 60~GB/s to 0.3--5~GB/s. \sys{} instead allocates its host pool with \texttt{cuMemCreate} on the GPU's host NUMA node, driver-owned memory that cannot be migrated. It maps the pool in 2~GB chunks into one reserved virtual address range, because a single large allocation can fail while the page cache holds model weight files. Spills and reloads always use copy engines. For MLA models without recurrent checkpoints, each GPU of a tensor-parallel replica keeps only its slice of each page, so the replica's host pools hold distinct pages, and a reload reads every GPU's slice.%

\paragraph{%
Bounded request history.}%
The request history used for eviction scoring (\S\ref{sec:impl-eviction-scoring}) keeps up to 4,096 arrivals and 128~MiB of distinct token IDs; both limits are configurable. Identical prompts share one immutable token array, identified by full token comparison after a hash lookup. Each arrival counts once; optional aging halves an arrival's weight after a configured number of newer arrivals. Scoring reads a snapshot of counts and pointers, so it neither holds the history lock nor copies long prompts.%

\section{Additional evaluation}
\label{sec:appendix-eval}

\begin{figure}[t]
  \centering
  \captionsetup[subfigure]{skip=0pt}
  \includegraphics[width=.95\columnwidth]{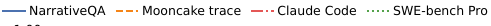}\par
  \begin{subfigure}[t]{.53\columnwidth}
    \centering
    \includegraphics[width=\linewidth]{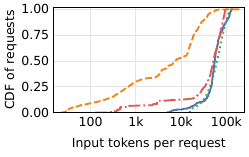}
    \caption{Input Sequence Length (ISL)}
    \label{fig:workload-io-cdf-input}
  \end{subfigure}\hfill
  \begin{subfigure}[t]{.45\columnwidth}
    \centering
    \includegraphics[width=\linewidth]{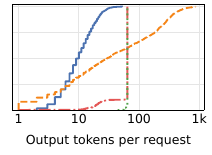}
    \caption{Output Sequence Length (OSL)}
    \label{fig:workload-io-cdf-output}
  \end{subfigure}
  \caption{%
  \textbf{Request lengths of the macrobenchmark workloads} (\S\ref{sec:eval-setup}), in Kimi K3 tokens.
  NarrativeQA, Mooncake trace and Claude Code: the warm-up and measured requests of a Kimi K3 rate point.
  SWE-bench Pro: every request of the replayed Codex trajectories. }%
  \label{fig:workload-io-cdf}
\end{figure}

\paragraph{%
Workload request lengths.}%
\figref{fig:workload-io-cdf} shows the input and output lengths of the macrobenchmark workloads. NarrativeQA, Claude Code and SWE-bench Pro prompts are mostly 20k--130k tokens, while half of the Mooncake trace's prompts are shorter than 10k tokens. Outputs are short: Claude Code and SWE-bench Pro cap them at 64 tokens, and NarrativeQA answers average 12 tokens.%

\begin{figure}[t]
  \centering
  \captionsetup[subfigure]{skip=0pt}
  \includegraphics[width=\columnwidth]{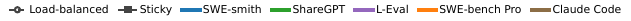}\par\vspace{-1pt}
  \begin{subfigure}[t]{.32\columnwidth}
    \centering
    \includegraphics[width=\linewidth]{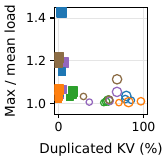}
    \caption{Duplication vs.\ load}
    \label{fig:routing-imbalance-tradeoff}
  \end{subfigure}\hfill
  \begin{subfigure}[t]{.32\columnwidth}
    \centering
    \includegraphics[width=\linewidth]{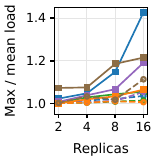}
    \caption{Load vs.\ replicas}
    \label{fig:routing-imbalance-replicas}
  \end{subfigure}\hfill
  \begin{subfigure}[t]{.32\columnwidth}
    \centering
    \includegraphics[width=\linewidth]{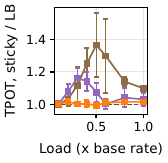}
    \caption{Decode slowdown}
    \label{fig:routing-imbalance-tpot}
  \end{subfigure}
  \caption{%
  \textbf{Sticky routing avoids duplication but unbalances load.}
  (a, b) plot the busiest replica's load over the mean. (a) and (b) use the base request rate; (a) has 4, 8 and 16 replicas (marker size). (c) disables prefix reuse for both policies, so only routing differs: 8 replicas, mean $\pm$ s.d.\ over five arrival seeds.}%
  \label{fig:routing-imbalance}
\end{figure}

\paragraph{Sticky routing and load imbalance.}
\label{sec:appendix-routing-imbalance}
\figref{fig:routing-imbalance} extends Figure~\ref{fig:cpu-eviction} to 16 replicas (simulated) with Poisson conversation arrivals. It compares load-balanced routing (fewest outstanding requests) with sticky routing, which keeps every turn of a conversation on the replica that served its first turn. Load-balanced routing leaves 29--97\% of cached KV on more than one replica, while sticky routing keeps this at or below 17\% (\figref{fig:routing-imbalance}a). Sticky routing instead unbalances load, more so with more replicas: with 16 replicas, the busiest replica carries 1.2--1.4$\times$ the mean load on SWE-smith, L-Eval and Claude Code (\figref{fig:routing-imbalance}b). With prefix reuse disabled for both policies, so that only routing differs, this imbalance raises mean TPOT by up to 1.36$\times$ on Claude Code and 1.16$\times$ on L-Eval at moderate load (\figref{fig:routing-imbalance}c).

\begin{figure}[t]
  \centering
  \captionsetup[subfigure]{skip=0pt}
  \includegraphics[scale=.83,trim=8bp 8.5bp 8bp 5.5bp,clip]{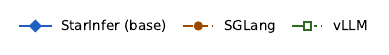}\par\vspace{-1pt}
  \begin{subfigure}[t]{.49\columnwidth}
    \centering
    \includegraphics[width=\linewidth]{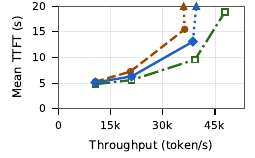}
    \caption{Mean TTFT}
    \label{fig:base-parity-ttft}
  \end{subfigure}\hfill
  \begin{subfigure}[t]{.49\columnwidth}
    \centering
    \includegraphics[width=\linewidth]{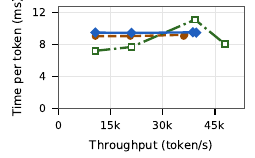}
    \caption{Time per output token}
    \label{fig:base-parity-tpot}
  \end{subfigure}
  \caption{%
  \textbf{\sys{} without memory pooling.} \sys{} with all weights resident, no cross-replica cache fetching and no deadline-aware chunking, against vLLM and SGLang; no system has host memory. DeepSeek-V3.2, NarrativeQA, 16 GB200 (3P1D).}
  \label{fig:base-parity}
\end{figure}

\paragraph{%
\sys{} without GPU memory pooling.}
\label{sec:eval-base-parity}
\figref{fig:base-parity} compares \sys{} with its memory pooling turned off against vLLM and SGLang, on DeepSeek-V3.2 with NarrativeQA and without host memory. This \sys{} keeps all weights resident, does not fetch cached state across replicas, evicts with local LRU, and does not chunk transfers.
\sys{}'s TTFT and peak throughput lie between the two baselines', and all three generate tokens at a similar speed. \sys{}'s gains in \S\ref{sec:evaluation} therefore come from memory pooling, not from a faster base engine.%

\begin{figure}[t]
  \centering
  \captionsetup[subfigure]{skip=0pt}
  \includegraphics[scale=.83,trim=8bp 7.5bp 8bp 5.5bp,clip]{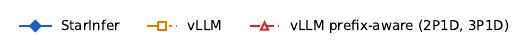}\par
  \begin{subfigure}[t]{.32\columnwidth}
    \centering
    \includegraphics[width=\linewidth]{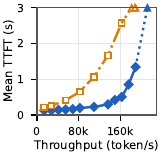}
    \caption{1P1D}
    \label{fig:replica-scaling-1p1d}
  \end{subfigure}\hfill
  \begin{subfigure}[t]{.32\columnwidth}
    \centering
    \includegraphics[width=\linewidth]{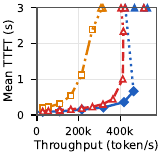}
    \caption{2P1D}
    \label{fig:replica-scaling-12p1d}
  \end{subfigure}\hfill
  \begin{subfigure}[t]{.32\columnwidth}
    \centering
    \includegraphics[width=\linewidth]{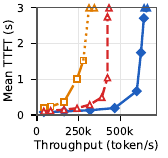}
    \caption{3P1D}
    \label{fig:replica-scaling-3p1d}
  \end{subfigure}
  \caption{\textbf{Scalability experiment with more replicas.} Mean time to
  first token and token throughput for \sys{} and vLLM with one, two and three prefill replicas sharing
  one decode replica (1P1D, 2P1D, 3P1D).
  Measured on 16 GB200 GPUs (NVL16) with DeepSeek-V3.2
  with L-Eval.
  }
  \label{fig:replica-scaling}
\end{figure}

\paragraph{Scaling prefill replicas.}\label{ssec:scalability}
\figref{fig:replica-scaling} shows how request latency and throughput change as prefill replicas are added.
With one, two and three prefill replicas, \sys{}'s sustainable rate grows to 13, 36, 48~req/s with mean TTFT of at most 1.1~s, while vLLM sustains 8, 16 and 18~req/s.
Under load-balanced routing, each added vLLM replica caches a smaller share of each document's prefixes, so its hit ratio falls from 81\% to 73\%; \sys{} instead fetches a prefix from whichever replica holds it (\S\ref{sec:design-retention}) and keeps about 98\%. Prefix-aware routing restores vLLM's hit ratio, but its throughput stops growing at 3P1D as decode latency rises on the shared decode replica. \sys{} also sends short uncached tails directly to the full-weight decode replica (\S\ref{ssec:weight-fetching}), which keeps the partial prefill replicas from stalling on weight fetches.%

\begin{figure}[t]
  \centering
  \includegraphics[scale=.83,trim=8bp 7.5bp 8bp 5.5bp,clip]{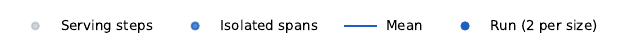}\par
  \captionsetup[subfigure]{skip=0pt}
  \begin{subfigure}[t]{.49\columnwidth}
    \centering
    \includegraphics[width=\linewidth]{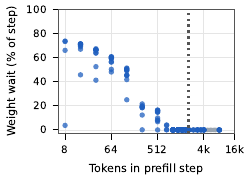}
    \caption{%
    Weight stall on prefill}%
    \label{fig:weight-wait-tokens}
  \end{subfigure}\hfill
  \begin{subfigure}[t]{.49\columnwidth}
    \centering
    \includegraphics[width=\linewidth]{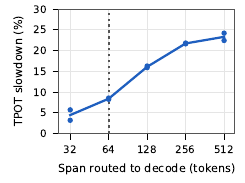}
    \caption{%
    TPOT slowdown on decode}%
    \label{fig:decode-span-tpot}
  \end{subfigure}
  \caption{\textbf{Short prefill spans: weight stalls versus decode slowdown.}
  48-layer K3, TP4 on B300. (a) The prefill replica fetches 10 layers per forward; each point is one step's weight wait as a share of its forward time. In L-Eval serving, waits total 0.6\% of prefill GPU time.
  (b) The decode replica runs 16 requests and receives one span every 250\,ms; the dotted line is the 64-token routing threshold.}%
  \label{fig:weight-wait-span}\label{fig:decode-span}
\end{figure}

\paragraph{Routing tail token to full-weight replica.}
At L-Eval's high hit ratio, a partial prefill replica mostly computes short uncached tails, and such forwards are too short to hide their weight fetches (\S\ref{ssec:weight-fetching}). With no tail routing, the prefill replicas stall on weights for over half of each forward and saturate, so TTFT reaches tens of seconds. Routing tails of up to 64 tokens to the full-weight decode replica sends about half of the requests past the prefill replicas and brings TTFT below a second; at 128 tokens nearly all requests bypass them and stalls disappear. Each routed tail adds prefill work to the decode replica's steps, so TPOT rises with the threshold.
\figref{fig:decode-span} isolates both sides of this tradeoff. On a partial prefill replica, a forward pass of at most 128 tokens spends half or more of its time waiting for fetched layers, whereas passes of 1K tokens or more hide the copies; on the decode replica,
one routed span every 250\,ms raises decode TPOT by 5--23\% for spans of 32--512 tokens.
The increase flattens for longer spans because a decode step's time is dominated by reading expert weights, which the added tokens share.%

\EvalScoringFigure
\paragraph{Improving utility scoring for replica-aware eviction.}
\label{sec:eval-scoring-overhead}
Replica-aware eviction is inherently more expensive to plan
than LRU: before deleting a copy, \sys{} checks how far the deletion would move
each recent request's distributed reuse boundary, whereas LRU only finds the
least recently used entry. The optimizations in
\S\ref{sec:impl-eviction-scoring} reduce planning time per evicting request
from 4.6~s to 12~ms (about 400$\times$) while selecting exactly the same
victims (\figref{fig:eval-scoring-plan}). Skipping copies that remain on
another replica gives the largest step (140 to 12~ms), because about two thirds
of the selected victims are such duplicates.
Planning remains slower than LRU because it evaluates reuse boundaries rather than simply looking up recency. Its time is not fully hidden: eviction runs when a request is admitted and needs memory (\S\ref{ssec:replica-aware-eviction-policy}), so that request, and the GPU, wait for the plan. TTFT therefore grows with scoring time per pass, and scoring off the eviction path lowers mean TTFT from 0.51 to 0.43\,s.%

\begin{figure}[t]
  \centering
  \captionsetup{skip=2pt}
  \captionsetup[subfigure]{font=footnotesize,skip=1pt}
  \includegraphics{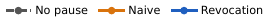}\par\vspace{-2pt}
  \begin{subfigure}[t]{.48\columnwidth}
    \centering
    \includegraphics[width=\linewidth]{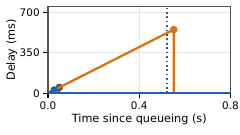}
    \caption{Source replica}
  \end{subfigure}\hfill
  \begin{subfigure}[t]{.48\columnwidth}
    \centering
    \includegraphics[width=\linewidth]{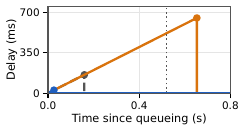}
    \caption{Destination replica}
  \end{subfigure}
  \caption{\textbf{Admission delay caused by stalled KV fetches.} (a) The source replica's request is stalled due to a fetch request. (b) The destination replica's request is stalled due to memory reserved for an incoming copy. "No pause" measures the admission delay when the KV fetch is not stalled artificially.}
  \label{fig:kv-fetch-progress-timelines}
\end{figure}

\paragraph{Revocation Protocol.}
\label{sec:eval-revocation}
A stalled fetch keeps the source's pin and the destination's reservation in place, so either replica can run short of memory and stop admitting local requests (\S\ref{sec:design-retention}). With an artificially paused fetch, local admission waits 552\,ms at the source and 653\,ms at the destination (Figure~\ref{fig:kv-fetch-progress-timelines}). Revocation releases both holds after a 10\,ms memory-pressure period, cutting these waits to 27 and 26\,ms; the fetching request recomputes its prefix instead.%

\begin{figure}[t]
  \centering
  \captionsetup{skip=2pt}
  \captionsetup[subfigure]{font=footnotesize,skip=1pt}
  \begin{subfigure}[b]{.48\columnwidth}
    \centering
    \includegraphics{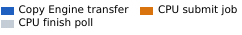}\par\vspace{-2pt}
    \includegraphics[width=\linewidth]{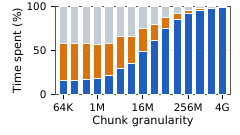}
    \caption{Time breakdown}
    \label{fig:ce-chunk-cost-breakdown}
  \end{subfigure}\hfill
  \begin{subfigure}[b]{.48\columnwidth}
    \centering
    \includegraphics[width=\linewidth]{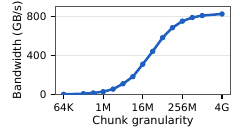}
    \caption{Effective bandwidth}
    \label{fig:ce-chunk-cost-bw}
  \end{subfigure}
  \caption{\textbf{Chunking cost.}
    4\,GB transfer over NVLink on B300 through \sys{}'s deadline-DMA issuer across 15 chunk granularities (64\,KiB to 4\,GB). (a)~Wall-time breakdown: \emph{Copy Engine transfer} (GPU peer DMA), \emph{CPU submit job} (candidate scan, \texttt{cudaEventRecord}, and \texttt{cudaMemcpyAsync}), and \emph{CPU finish poll} (finish \texttt{cudaEventRecord}, \texttt{cuStreamBatchMemOp} completion flag, host polling, and \texttt{cudaEventElapsedTime}). (b)~Effective bandwidth of transferring 4\,GB.}
  \label{fig:ce-chunk-cost}
\end{figure}

\paragraph{Chunking cost.}
\label{sec:eval-chunk-cost}
\figref{fig:ce-chunk-cost} measures a standalone 4\,GB peer weight transfer on B300 as chunk granularity varies from 64\,KiB to 4\,GB (\S\ref{sec:design-overlap}). Because each chunk incurs nearly constant CPU submission and finish-polling overhead, fine-grained chunking spends most of its time outside data movement (\figref{fig:ce-chunk-cost-breakdown}) and loses effective bandwidth (\figref{fig:ce-chunk-cost-bw}). Coarser chunks amortize these fixed costs, reaching 91\% of unchunked bandwidth at 256\,MiB (752\,GB/s) and 96\% at 512\,MiB (789 vs.\ 826\,GB/s).

\begin{figure}[t]
  \centering
  \captionsetup[subfigure]{skip=0pt}
  \includegraphics[scale=.83,trim=8bp 7.5bp 8bp 5.5bp,clip]{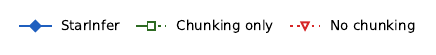}\par
  \begin{subfigure}[t]{.49\columnwidth}
    \centering
    \includegraphics[width=\linewidth]{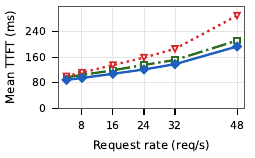}
    \caption{Mean TTFT}
    \label{fig:chunking-only-ttft}
  \end{subfigure}\hfill
  \begin{subfigure}[t]{.49\columnwidth}
    \centering
    \includegraphics[width=\linewidth]{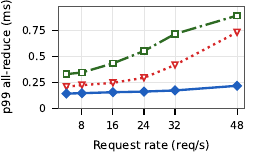}
    \caption{p99 all-reduce time}
    \label{fig:chunking-only-allreduce}
  \end{subfigure}
  \caption{\textbf{Fixed-size chunking alone.} NarrativeQA in the setup of Figure~\ref{fig:comm-interference}. \emph{Chunking only} cuts every transfer into 256\,MiB chunks and alternates among the transfers that are ready; it uses no deadlines and does not know when an all-reduce or decode needs the link.}
  \label{fig:chunking-only}
\end{figure}

\paragraph{Fixed-size chunking.}
\label{sec:eval-chunk-only}
\figref{fig:chunking-only} asks whether chunking by itself would suffice. We run NarrativeQA as in Figure~\ref{fig:comm-interference} with a scheduler that only cuts every transfer into 256\,MiB chunks and alternates among the transfers that are ready, without deadlines and without knowing when an all-reduce or decode needs the link. Chunking alone lets a KV transfer pass between weight chunks, so its P$\to$D copy sometimes matches \sys{}'s. But its chunks overlap all-reduces and the GPUs of a replica drift apart on the streamed layers: p99 all-reduce time is 2.3--4.1$\times$ that of \sys{} and above not chunking at all, a forward waits 15--23\% longer for its weights, and mean TTFT is 9--12\% higher.%

\paragraph{Comparison with Pipeline parallelism.}\label{sec:appendix-pp}
Pipeline parallelism (PP) partitions the layers across GPUs and exchanges only activations between stages; it is therefore commonly used when a model exceeds the memory of a single GPU or when interconnect bandwidth is limited~\cite{trtllm-parallelism}.
However, micro-batches with unequal prefill and decode work, introduce pipeline bubbles~\cite{sarathi-serve}, and within a scale-up domain the abundant interconnect bandwidth diminishes the value of PP's reduced communication.

\section{Additional related works}
\label{sec:appendix-related}
\paragraph{%
Differences from traditional memory pooling.}%
Rack-scale memory pooling in \sys{} differs from traditional memory pooling~\cite{legoos,aifm,carbink,pond} in three ways. First, memory fetching is performed at the application level, and is sensitive to interfering with the main inference application (such as slowing down kernel launching). Second, we leverage application-level information to codesign with the memory pooling layer, such as by differentiating between recency-based accesses (e.g. KV cache, recurrent state) that require managing state eviction explicitly and sequential access (e.g. model layers) where we do prefetching. Third, we manage communication explicitly, balancing deadlines, granularity and transfer priorities to minimize interference.%

\paragraph{Hybrid prefix caching.}
SGLang's Unified Radix Cache~\cite{sglang-unified} separates token matching
from component validity: a prefix is reusable only when all active
validators accept it. HiCache preserves component identity across GPU,
host, and external storage. SGLang also provides a shared GPU memory
pool for hybrid state~\cite{sglang-cache-controls}.
Jenga~\cite{jenga} already coordinates heterogeneous allocation and
layer-specific cache rules: it uses compatible backing pages,
request-associated allocation, aligned eviction orders, and intersections
of valid hit positions.
Marconi~\cite{marconi} controls recurrent
checkpoint admission and uses compute-aware eviction; Sparse Prefix
Caching~\cite{sparse-prefix} studies checkpoint placement. Our distributed
reuse boundary captures a prefix supported jointly by A's KV and B's
\looseness=-1 checkpoint, although neither has a complete hit.
\looseness=-1 \sys{} uses this boundary to decide which copies to retain across replicas.%

\paragraph{Remote fetching and source scheduling.}
MemServe pools GPU and host memory and supports asymmetric TP/PP
transfer~\cite[\S4]{memserve}. It already fetches historical KV from
peers and compares transfer with recomputation~\cite[\S5.3]{memserve}.
Its interface is a \emph{sender-driven push}: the source requests
destination allocation, sends KV, and completes after receiver
acknowledgement~\cite[\S4.3]{memserve}.
Its global
directory receives no local-eviction notifications and relies on a
minutes-scale TTL~\cite[\S6]{memserve}; it does not describe
dependency-aware cross-replica eviction.
In \sys{}, the destination replica instead fetches the state, controlling its own reservation and transfer timing, while distributed reference counting and revocation protect admission at both replicas (\S\ref{sec:design-retention}).%

\paragraph{Routing, remote computation, and partial reuse.}
Preble~\cite{preble} balances cache affinity against queueing and
eviction cost. DistServe separates prefill and decode~\cite{distserve},
while Llumnix migrates running requests to rebalance load~\cite{llumnix}.
These mechanisms change where computation runs rather than jointly
selecting which cached state survives across replicas.
TokenLake~\cite{tokenlake} sends attention queries to
cached segments; SwiftCache~\cite{swiftcache} borrows GPU cache capacity
across models over NVLink.
\sys{} instead copies cached state into the destination replica and decides which copies survive across replicas.%

The vLLM generalized-reuse RFC~\cite{vllm-generalized-reuse} and
AsymCache~\cite{asymcache} address non-prefix-complete reuse. Fetching a
hole that exists elsewhere is distinct from reconstructing state missing
everywhere; recurrent snapshots and convolution history constrain the
latter. Explicit placement manifests also appear in Mooncake's
heterogeneous-resharding RFC~\cite{mooncake-resharding-rfc}.

\paragraph{Weight sharing and KV offloading.}
DWDP~\cite{li2026dwdp} partitions MoE experts across the GPUs of an NVL72 prefill group and prefetches the missing experts of the next layer from peers with copy engines. Each GPU then progresses without expert-parallel collectives. DWDP keeps attention weights replicated and uses the partitioning for throughput, not cache capacity. \sys{} instead stores selected layers on partial-weight replicas and spends the freed memory on cached state, choosing the residency factor by prefill time (\S\ref{ssec:weight-fetching}). HiSparse~\cite{vllm-hisparse} keeps a request's full KV in host memory and copies the rows selected by sparse attention into a GPU hot buffer. It offloads KV only, its host pool is private to each replica, and it does not fetch from peer GPUs. \sys{} complements such host tiers with peer GPU memory, which has $3.4\times$ the bandwidth of host memory on GB200/GB300 (\S\ref{sec:background}).%

\paragraph{%
Scale-up and scale-out.}%
Disaggregated serving and distributed KV caches move state over the scale-out network: prefill-to-decode KV transfers and remote cache reads cross RDMA~\cite{distserve,mooncake,lmcache-p2p}. Like host memory, this remote memory is a capacity tier behind local HBM. Cross-GPU bandwidth in a GB300 NVL72 domain is $17\times$ that of H100 over RDMA (\S\ref{sec:introduction}), so \sys{} instead uses peer HBM as working memory that replicas fetch from during serving. The two are complementary: \sys{} pools memory within a scale-up domain, and scale-out caches can still serve prefixes across domains. Scale-out networks also provide traffic management, such as RDMA QoS~\cite{uccl-tran}, that scale-up domains lack, which motivates \sys{}'s software-managed transfer scheduling (\S\ref{sec:design-retention}).%

\paragraph{Coordinated asynchronous copying.}
TENT~\cite{tent} coordinates data movement across heterogeneous
interconnects in disaggregated LLM serving. It divides transfers into slices,
selects paths using live link telemetry, and reroutes slices around degraded
links. \sys{} uses deadline-aware chunking to schedule weight and KV transfers
according to when inference computation needs their data.

Copier~\cite{he2025copier} exposes segment completion, consumer-triggered
promotion, dependency tracking, and CPU/DMA dispatch as an OS service.
It also absorbs redundant intermediate copies and allocates service by
copied bytes.
\sys{} instead schedules copies by when inference needs each transfer's data and defers them around latency-sensitive collectives (\S\ref{sec:design-retention}).%

\clearpage
\end{document}